# Reimagining National Entrance Examinations: A Technology-Based Architecture for Secure, Fair and Resilient Examinations

Bijendra Nath Jain
Department of Computer Science and Engineering
Indraprastha Institute of Information Technology Delhi, India
bnjain@iiitd.ac.in

**Abstract:** Large-scale national entrance examinations face two fundamental challenges: preventing advance leakage of examination papers and ensuring fairness across multiple examination sessions. This paper proposes a technology-based architecture that addresses these challenges through a fundamental departure from conventional secrecy-based examination systems.

The proposed near-zero-secrecy architecture relies on a large, academically reviewed and psychometrically calibrated Question Bank, whose contents progressively become publicly accessible through regular practice examinations. AI-assisted question generation, verification and multilingual translation facilitate the creation and maintenance of the Question Bank. Controlled pilot examinations provide empirical response data for estimating question parameters using Item Response Theory (IRT).

The paper develops a mathematical framework and algorithms for automated, randomised, just-in-time assembly of examination papers that satisfy prescribed academic requirements and exhibit comparable psychometric characteristics across sessions. Cryptographic safeguards and a distributed examination infrastructure support secure and resilient examination administration.

Computational illustrations demonstrate the underlying mathematical framework and paper-assembly algorithms. The proposed architecture offers a means of substantially reducing dependence on secrecy while improving transparency and supporting fairness. Its adoption, however, requires extensive psychometric, computational, security and operational validation.

## 1. Introduction

The official JEE Main and NEET (UG) information bulletins provide the examination-specific context for this paper [21, 22]. National entrance examinations play a critical role in determining access to higher education and professional opportunities. In India, examinations taken by hundreds of thousands or millions of candidates must be conducted across geographically dispersed examination centres, frequently in multiple sessions and sometimes in several languages. Their credibility depends on the academic quality of the questions, the security of examination administration and parity between question papers used for different sessions.

Two particularly important challenges arise in conducting such examinations.

**A.** **Vulnerability of examination papers to advance leakage:** Conventional examination systems address this risk primarily through secrecy. Examination questions are prepared and reviewed under restricted conditions, assembled into papers, and protected through successive stages of storage, transportation and distribution. These arrangements may involve numerous individuals and organisations over extended periods. A compromise at any stage can undermine the examination, potentially requiring its cancellation or re-administration.

**B.** **Ensuring fairness of examinations conducted in multiple sessions using different question papers:** Even when papers satisfy identical syllabus requirements, they may differ in difficulty and in their ability to distinguish among candidates with different levels of proficiency. Consequently, candidates appearing in different sessions may *not* be assessed under psychometrically comparable conditions. Ensuring such comparability is therefore an essential requirement of a fair examination system.

Computer-based testing provides opportunities to address these challenges, but merely replacing printed examinations with computer-based examinations is insufficient. A computer-based examination may still rely on questions and completed papers prepared well in advance, while differences in the psychometric characteristics of papers administered across sessions may remain unresolved. A more fundamental redesign of the examination architecture is required.

## 1.1 The Proposed Architectural Approach

This paper proposes a technology-based architecture that addresses examination security and fairness through a combination of mutually supporting mechanisms.

To reduce opportunities for advance leakage, the completed examination paper would be assembled automatically shortly before its scheduled administration. This **just-in-time assembly** would substantially reduce both (i) the period during which the completed paper must remain confidential, and (ii) the opportunities for human access to it.

Such an approach requires a sufficiently large digital question bank whose questions have been prepared, academically reviewed and approved well in advance. The bank must contain questions covering the prescribed syllabus and a suitable range of difficulty and discrimination characteristics, enabling the automated construction of different examination papers.

AI-assisted question generation and quality assurance can facilitate creation and maintenance of such a bank at the scale required for national examinations, subject to appropriate verification and expert approval.

To address fairness across multiple sessions, questions in the bank must also be psychometrically calibrated using empirical response data. The proposed architecture envisages controlled pilot examinations for estimating the parameters of questions under Item Response Theory (IRT) [1]. These parameters would enable an automated assembly system to construct papers satisfying prescribed academic requirements while approximating common targets for their Test Characteristic Curves (TCCs) and Test Information Functions (TIFs), drawing on established IRT and constrained test-assembly methods [1, 6].

The architecture makes a further departure from conventional examination practice. **Its security does not depend on maintaining the secrecy of individual questions in the bank.** The examination authority may make substantial portions of the bank publicly accessible through regular practice examinations, while retaining control over the repository and the operational eligibility of questions.

The critical information requiring confidentiality is the particular selection and arrangement of questions constituting an operational examination paper. Since this selection is made only shortly before administration, the duration for which the completed paper must remain confidential is substantially reduced.

This approach is termed a **near-zero-secrecy architecture**. The term does not imply the elimination of secrecy or security controls. Rather, it reflects a deliberate reduction in the extent and duration of confidentiality requirements.

## 1.2 Security and Psychometric Comparability

The two principal objectives of the architecture are closely related but distinct.

A. Automated, just-in-time assembly primarily addresses the security problem. It reduces opportunities for advance leakage by minimising the time during which a completed paper exists and limiting the number of individuals who can access it.

B. Psychometric calibration and target-based automated assembly primarily address the fairness problem. They permit different papers to be constructed with comparable expected numbers of correct answers and measurement precision across the relevant range of candidate proficiency.

The architecture therefore integrates question-bank development, controlled pilot testing, public practice examinations, psychometric calibration, automated paper assembly and secure electronic delivery into a single system.

The resulting examination papers must satisfy both academic requirements, such as syllabus coverage and distribution of questions across topics, and psychometric requirements governing their overall measurement characteristics.

Matching prescribed psychometric targets does not, by itself, guarantee fairness. Differences in prior exposure to questions, unreliable calibration or other differences among candidate populations may affect examination outcomes. These limitations must be investigated through controlled experiments and operational validation.

### 1.3 Scope of the Paper

The proposed architecture is intended primarily for large-scale, computer-based examinations comprising objective questions, particularly multiple-choice questions (MCQs).

The central architectural idea of combining a large, publicly accessible Question Bank with automated, just-in-time assembly and secure electronic distribution of examination papers was outlined by the author in June 2025 [2]. The approach was subsequently discussed in the context of reforming national entrance examinations in June 2026 [3] and developed further in a detailed proposal submitted to the Empowered Committee on Examination Reforms in 2026 [4]. The present paper extends these earlier proposals by developing a mathematical framework for educational eligibility and psychometric comparability, a more detailed security and examination-administration architecture, and procedures for simulation, validation and phased implementation.

The paper develops the principal components of the architecture, including (i) creation and maintenance of a quality-assured bank of questions in multiple languages, (ii) controlled pilot testing and psychometric calibration, (iii) automated just-in-time assembly of comparable examination papers, and (iv) cryptographic protection during transmission to examination centres and secure administration.

The paper also examines the principal security threats, psychometric limitations and experimental validation requirements associated with the proposed architecture.

The contribution lies not in the invention of question banking, IRT, automated test assembly or cryptographic protection *individually*, but in their integration into an examination architecture designed to reduce dependence on prolonged secrecy while supporting fairness across multiple sessions.

## 2. Design Objectives and Architectural Requirements

The proposed architecture seeks to achieve three overarching objectives:

**A.** **Security:** Reduce opportunities for advance leakage of examination papers by minimising the duration for which completed papers must remain confidential and limiting access to them.

**B.** **Fairness:** Enable the construction of examination papers that satisfy common academic requirements and exhibit comparable psychometric characteristics across multiple examination sessions.

**C.** **Resilience:** Support reliable, scalable and secure examination administration across numerous centres and sessions, including the ability to withstand or recover from operational disruptions.

Achieving these objectives requires several mutually dependent architectural components.

### 2.1 Automated, Just-in-Time Assembly

The completed operational examination paper should be assembled automatically as close as operationally feasible to its scheduled administration. The assembly process should require minimal human intervention and should not depend on subject experts reviewing or approving the completed paper immediately before the examination.

Academic review, question approval and specification of examination requirements must therefore be completed well in advance.

Once assembled, the paper must be protected against unauthorised access or modification until its authorised release.

### 2.2 A Large, Quality-Assured and Psychometrically Calibrated Question Bank

Automated assembly requires a sufficiently large and diverse collection of questions that have undergone rigorous academic review and approval.

The bank must provide adequate coverage of the prescribed syllabus, topics and intended learning outcomes, together with questions spanning an appropriate range of difficulty and discrimination.

Question development and quality assurance may employ AI-assisted methods to generate candidate questions, produce controlled variants, identify potential errors and support expert review. Only questions satisfying prescribed academic approval and psychometric calibration requirements would become eligible for operational use.

Each question must be associated with metadata to support automated selection, including its academic classification, operational eligibility and psychometric parameters.

The question bank must be maintained continuously through the introduction, review, revision, recalibration and retirement of questions.

### 2.3 Psychometrically Comparable Examination Papers

Questions must undergo controlled pilot testing to obtain empirical response data for psychometric calibration. The estimated parameters must be expressed on a common proficiency scale so that questions can be combined meaningfully in different examination papers.

The examination authority would specify academic constraints and target psychometric characteristics for operational papers. An automated assembly algorithm would then select eligible questions to construct papers whose TCCs and TIFs approximate the prescribed targets within specified tolerances, using established principles of IRT and automated test assembly [1, 6].

The resulting papers will have undergone automated verification of their academic and psychometric requirements before administration.

### 2.4 Public Practice Examinations and Controlled Pilots

The proposed architecture does not depend on maintaining the secrecy of individual questions in the bank. The examination authority may therefore make substantial portions of the bank accessible through regularly administered public practice examinations, while retaining control over operational eligibility of questions in a repository.

Public practice examinations would provide candidates with an authoritative source of preparation material and opportunities for self-assessment. Public scrutiny could also help identify errors, ambiguities and other deficiencies in questions, complementing formal academic quality assurance.

Controlled pilot examinations would serve a different purpose. They would provide empirical response data required for psychometric calibration and periodic recalibration of questions. Since questions administered during pilots will necessarily have been exposed to participating candidates, the architecture must tolerate such exposure without depending on their continued confidentiality.

Nevertheless, prior exposure may affect the psychometric characteristics of questions and create unequal advantages among candidates. The extent of these effects, and measures required to address them, must be investigated through empirical studies.

### 2.5 Multilingual Examination Requirements

National entrance examinations in India are often administered in several languages. The question bank must therefore support the preparation and maintenance of academically equivalent versions of questions in the languages prescribed by the examination authority.

AI-assisted translation may be used to prepare question versions in prescribed Indian languages. Such translations must undergo verification by qualified subject and language experts to ensure preservation of intended meaning, technical terminology, numerical information, answer options and cognitive requirements.

The possibility that corresponding language versions may exhibit different psychometric characteristics must also be investigated. Linguistic equivalence alone cannot establish that questions translated into different languages function identically across candidate populations.

The architecture must consequently support version control, multilingual quality assurance and, where feasible, language-specific psychometric analysis.

### 2.6 Secure and Resilient Examination Administration

The architecture must provide secure assembly, transmission and administration of operational examination papers across geographically distributed examination centres. The assembled paper must be protected cryptographically against unauthorised disclosure or modification. Access to the paper by authenticated examination centres must also be controlled until its release is authorised.

Just-in-time assembly and delivery must be completed reliably within a prescribed time interval. The architecture must therefore provide mechanisms to address failures or delays in assembly, verification or delivery without compromising examination security, and for examinations to be conducted across numerous centres and sessions without requiring prolonged storage of examination papers.

## 3. The Proposed Near-Zero-Secrecy Architecture

The proposed architecture separates preparation and psychometric calibration of individual questions in the bank from construction of operational examination papers. Questions are developed, reviewed, calibrated and maintained well in advance, whereas a particular operational paper is assembled algorithmically shortly before its scheduled administration.

The architecture comprises two interconnected processes: (i) a continuing process for developing and maintaining a bank of eligible questions, and (ii) a time-constrained process for assembling and securely delivering operational examination papers.

### 3.1 Preparation and Maintenance of the Question Bank

The first process establishes a repository of questions suitable for automated assembly.

Questions may be developed by subject experts or generated with assistance from AI-based systems. AI may also be employed to produce controlled variants of existing questions, prepare solutions and explanations, and perform preliminary checks for correctness, ambiguity, duplication and syllabus conformity.

AI-generated questions and variants must undergo prescribed verification procedures and review by qualified subject experts before receiving academic approval. Automated checks can assist this process but cannot substitute for verification and approval by subject experts.

For multilingual examinations, corresponding versions of approved questions shall be prepared and verified in accordance with the procedures described in Section 8.

Approved questions are organised in a structured digital repository. Each question is assigned a unique identifier and metadata describing its academic classification, language versions, review status and other attributes relevant to examination assembly.

Academic approval is followed by psychometric calibration using empirical student responses to controlled pilot examinations. Calibration applies to individual questions rather than to templates from which questions may have been generated. Each generated variant is therefore treated as a distinct question for purposes of establishing its psychometric characteristics.

Item parameters estimated under an appropriate IRT model [1] are recorded in the repository, together with information about operational eligibility.

The repository is maintained continuously through addition of new questions, revision of existing questions, periodic review and updating of psychometric characteristics and withdrawal of questions that no longer satisfy prescribed requirements.

The result is a large collection of academically approved and psychometrically calibrated questions from which operational papers can be constructed immediately before an examination without requiring further manual review of individual questions.

### 3.2 Public Practice Examinations and Question Exposure

The architecture permits substantial public access to questions without making their continued secrecy a condition of examination security.

The examination authority may release questions through regularly administered practice examinations. These provide candidates with an authoritative source of preparation material and opportunities for self-assessment and guidance. Public scrutiny may also help identify errors or ambiguities that warrant further expert review. The practice-paper interface may provide a separate facility for students to report questions with no correct option, multiple correct options or ambiguous wording. Such reports may be aggregated and referred for academic review without changing the four-option examination format.

Controlled pilot examinations have a different purpose: obtaining response data for psychometric calibration of individual questions. Questions administered during pilots are necessarily exposed to participating candidates. Preferably, those questions are also released through public practice examinations.

The examination authority retains control over the repository, including introduction, approval, revision and withdrawal of questions. Public accessibility does not imply unrestricted access to every question or require the administration to disclose every change made to the repository.

The proposed architecture does not envisage publication of the entire Question Bank as a downloadable database. Instead, questions would progressively become accessible to candidates through regularly administered public practice examinations and controlled pilot examinations. Nevertheless, the security of the architecture does not depend on preventing interested parties from progressively reconstructing the Question Bank through these examinations. Even if the contents of the entire bank become known, the composition of a particular operational examination paper remains undetermined until its just-in-time assembly.

An important distinction is therefore maintained between **control over the question bank** and **dependence on secrecy of its contents**.

The architecture must remain secure even when substantial portions of the bank become known to candidates. However, prior exposure may affect candidate performance and estimated item parameters. Such effects require empirical investigation and appropriate controls to preserve psychometric comparability.

### 3.3 Specification of Examination Requirements

Before an operational examination, the examination authority specifies requirements that every paper must satisfy. This includes total number of questions, prescribed syllabus coverage, distribution across subjects and topics, and any additional constraints concerning question types or intended cognitive skills.

Psychometric requirements are expressed through target characteristics of the examination paper. In particular, a target Test Characteristic Curve (TCC) specifies desired expected numbers of correct answers across a relevant range of candidate proficiency, while a target Test Information Function (TIF) specifies desired measurement precision across that range. These targets must be defined on a common proficiency scale and must be compatible with available questions and academic constraints. The examination authority also establishes acceptable tolerances for deviations from the targets. TCC and TIF are established IRT measures [1]. Constrained test assembly provides the methodological foundation for targeting such characteristics [6, 11]. The examination authority would determine the particular tolerances used here.

Specification of these requirements is completed before operational paper assembly. The subsequent automated process is responsible for selecting a combination of eligible questions resulting in an assembled operational paper that meets specified targets.

### 3.4 Automated Construction of Psychometrically Comparable Papers

Given a calibrated question bank and prescribed examination requirements, construction of an operational paper becomes a constrained test-assembly problem.

The assembly system selects a specified number of eligible questions while satisfying mandatory academic constraints. Among feasible combinations, it seeks a paper whose TCC and TIF approximate prescribed targets within acceptable tolerances. This approach builds upon existing research on IRT-based automated test assembly [5, 6, 11]; the specific acceptance tolerances are defined for the proposed architecture.

The objective is not to select questions of identical difficulty or to produce multiple question papers with identical questions. Different combinations of questions may yield sufficiently comparable Test Characteristic Curves (TCCs) and Test Information Functions (TIFs) across relevant proficiency levels.

The mathematical formulation of target characteristics, optimisation criteria and assembly procedures is developed in Section 5.7.

### 3.5 Just-in-Time Assembly and Secure Delivery

Operational paper assembly is initiated only shortly before the scheduled examination, within a secure computing environment. The assembly system selects a combination of eligible questions, verifies compliance with prescribed requirements and produces the completed paper without requiring subject experts or examination officials to inspect or approve it at that stage.

The completed paper is then secured and transmitted through authenticated, secure communication channels to examination centres. Receiving systems must verify origin authenticity and integrity of received material. Access to paper contents remains restricted until the prescribed release time.

These operations must be completed within a defined time interval. Accordingly, assembly, verification and delivery procedures must be designed and tested for reliable operation, including appropriate handling of failures.

The security advantage derives from (i) minimising the interval between construction and administration of the completed paper, and (ii) limiting opportunities for unauthorised access during that interval.

### 3.6 Information Requiring Protection

The proposed architecture distinguishes among three categories of information and associated security requirements:

**A.** Individual questions in the bank need not remain confidential. Questions may be exposed through public practice examinations or controlled pilots without becoming ineligible for operational use.

**B.** The particular selection and arrangement of questions constituting an operational paper must remain confidential until its authorised release. Automated, just-in-time assembly substantially reduces the duration of this confidentiality requirement.

**C.** Integrity and authenticity of the question bank, academic approvals, psychometric parameters, assembly software and examination-delivery mechanisms must be protected continuously.

Unauthorised modification of any of these could compromise examination security or fairness, even without disclosure of a completed paper.

This distinction is central to the near-zero-secrecy approach. It reduces dependence on prolonged confidentiality of examination material without relaxing requirements for integrity, authenticity or protection of operational papers.

## 4. Development, Quality Assurance and Psychometric Calibration of the Question Bank

A central requirement of the proposed architecture is a large question bank containing academically approved and psychometrically calibrated questions. Development of such a bank requires a systematic process combining AI-assisted question generation, automated verification, expert review and psychometric calibration using empirical data.

The proposed process comprises three phases: (1) generation of candidate questions from prescribed curriculum, (2) academic quality assurance of individual questions, and (3) psychometric calibration and approval for operational use. AI-assisted methods and expert oversight play complementary roles throughout these phases. Subject experts contribute to curriculum interpretation, question design, academic review and investigation of anomalous question performance, while psychometric specialists oversee calibration and related statistical decisions. Figure 4.1 illustrates the principal activities and outputs of this three-phase process.

### 4.1 Phase 1: Curriculum Analysis, Template Development and Question Generation

Question development begins with a systematic analysis of the prescribed syllabus and the concepts, principles and problem-solving skills that candidates are expected to master. For examinations such as JEE and NEET, the relevant official syllabuses and NCERT textbooks provide important references for this analysis [21b], [22], [24]. Where necessary, the authority shall establish the correspondence between the prescribed examination syllabus and the NCERT textbooks before developing the question bank.

AI-assisted methods may be employed to analyse curriculum content and develop a structured taxonomy of topics, concepts, mathematical relationships and skills to be assessed. This taxonomy provides a basis for systematic curriculum coverage and subsequent generation of candidate questions.

An important element of the proposed approach is the development of question templates. A template represents a general question structure from which multiple distinct questions can be generated through controlled variations in numerical parameters, conditions, representations or other relevant attributes. Template-based automated item generation has an established foundation in assessment research [7].

AI-assisted systems may generate candidate templates, which are reviewed by subject experts for academic correctness, syllabus conformity and suitability for assessment. Approved templates are maintained in a repository for subsequent question generation.

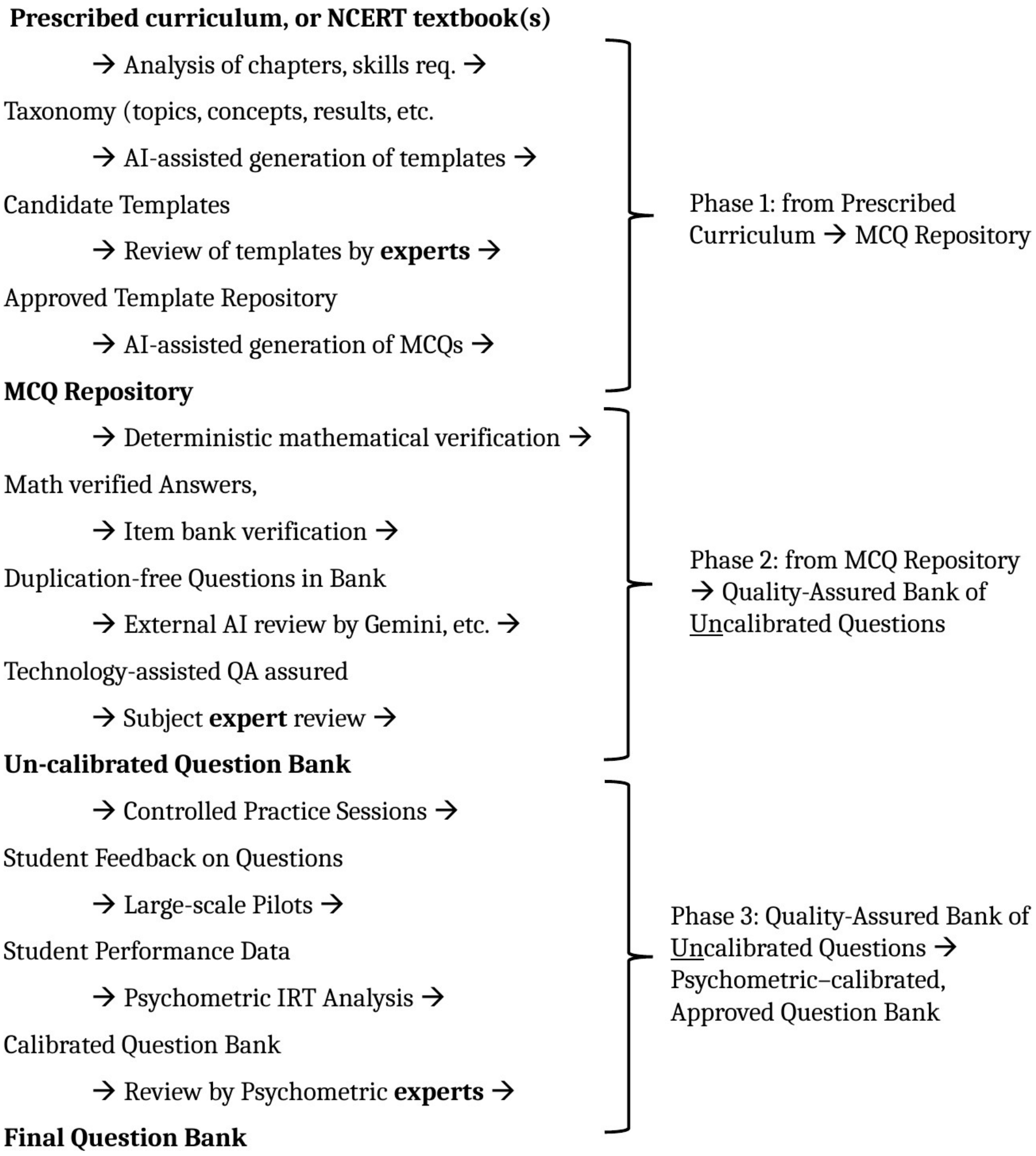

Figure 4.1 Three-phase development of a quality-assured and psychometrically calibrated question bank.

Table 4.1 illustrates template-assisted generation of candidate MCQs from two Probability templates, followed by independent mathematical verification of the generated questions.

Table 4.1. Illustrative template-assisted generation and verification of probability MCQs

**Part A. Template-Assisted Generation of Candidate MCQs**

Curriculum topic: Probability of Events (NCERT Class XI Mathematics)

Assessment objective: Application of probability identities involving 2 or 3 events.

| **Templates:** | **Questions:** | **Answer Options:** |
| --- | --- | --- |
| 1: Given probabilities involving two events, determine another probability using the addition theorem or a related probability identity. | Q1: Given $P(A)=3/5$, $P(B)=1/2$, and $P(A \cap B) = 1/5$, determine $P(A \cup B)$. | (A) 7/10;<br>(B) 9/10;<br>(C) 4/5;<br>(D) 1/2 |
| | Q2: Given $P(A)=7/10$ and $P(A \cap B) = 1/5$, determine $P(A \cap B')$. | (A) 1/2;<br>(B) 3/10;<br>(C) 7/10;<br>(D) 1/5 |
| 2: Given probabilities involving three events and their intersections, determine | Q3: Given $P(A)=3/5$, $P(B)=1/2$, $P(C)=2/5$, | (A) 17/20;<br>(B) 19/20; |
| the probability of their union using the inclusion–exclusion principle. | $P(A∩B) = 1/5$, $P(B∩C) =1/10$, $P(C∩A) = 1/10$, and $P(A∩B∩C) = 1/20$, determine $P(A∪B∪C)$. | (C) 1;<br>(D) 23/20 |

**Part B. Independent Mathematical Verification of Generated MCQs**

| Question: | Verification performed: | Verification outcome: |
|---|---|---|
| Q1 | Verify consistency of the supplied probabilities; apply the addition theorem; check the four answer options. | Accepted. The probabilities are feasible and $P(A ∪ B) = 9/10$.<br>Correct Answer: (B). |
| Q2 | Verify consistency of the supplied probabilities; apply the identity $P(A ∩ B') = P(A) - P(A ∩ B)$; check the four answer options. | Accepted. The probabilities are feasible and $P(A ∩ B') = 1/2$.<br>Correct option: (A). |
| Q3 | Apply the inclusion–exclusion principle; verify that the calculated probability lies between 0 and 1; check consistency of the supplied probabilities. | Rejected. The supplied values imply $P(A ∪ B ∪ C) = 23/20 > 1$, which is mathematically impossible. |

**Part C. Verification calculations supporting Parts A and B**

| Question: | Verification calculations: |
|---|---|
| Q1 | Addition theorem gives:<br>$P(A∪B) = P(A) + P(B) - P(A∩B) = 3/5+1/2-1/5 = 9/10$.<br>The supplied probabilities must also satisfy the feasibility condition:<br>$\max(0, P(A)+P(B)-1) ≤ P(A∩B) ≤ \min(P(A), P(B))$, or $1/10≤1/5≤1/2$, confirming that the supplied probabilities are feasible.<br>Furthermore, exactly one answer option, (B), equals 9/10.<br>The question is therefore accepted. |
| Q2 | Using the identity $P(A∩B') = P(A) - P(A∩B)$, $P(A∩B') =7/10-1/5=1/2$.<br>The supplied probabilities are feasible since $0≤1/5≤7/10≤1$.<br>Exactly one answer option, (A), equals 1/2. The question is therefore accepted. |
| Q3 | The inclusion–exclusion principle gives:<br>$P(A∪B∪C) = P(A) + P(B) + P(C) - P(A∩B) - P(B∩C) - P(C∩A) + P(A∩B∩C)$<br>$= 3/5+1/2+2/5-1/5-1/10-1/10+1/20 =23/20>1$.<br>Since a probability cannot exceed 1, the supplied values are mathematically inconsistent. The question is therefore rejected, even though the calculated value 23/20 appears among the answer options. |

The principal approach to question generation is Template-Assisted Generation (TAG), in which multiple questions are produced through controlled variations of academically approved templates [7]. AI-Generated Questions (AGQ), generated directly from curriculum specifications and intended learning outcomes [8], may also supplement this process. However, each such question must be associated with an existing academically approved template or a newly developed template that subsequently receives academic approval. Regardless of the generation approach, every individual question must undergo the prescribed academic quality assurance, psychometric calibration and approval before becoming eligible for operational use.

### 4.2 Phase 2: Academic Quality Assurance of Generated Questions

Candidate questions undergo a sequence of automated checks and expert reviews before admission to the quality-assured question bank.

For questions involving mathematical reasoning, deterministic verification procedures may be used to establish correctness of answers, validity of numerical conditions and consistency of answer options. Such verification is particularly useful for detecting errors that may not be apparent from inspection of an AI-generated solution.

Automated methods may also identify duplicate or substantially equivalent questions and detect inconsistencies or possible ambiguities. Independent AI-based review can provide an additional assessment of correctness, clarity and conformity with prescribed requirements.

These procedures are followed by review by qualified subject experts. Expert review establishes whether each question is academically correct, unambiguous, consistent with prescribed curriculum and appropriate for the intended examination.

Approval of a question template does not imply approval of every question generated from it. Each generated question must satisfy prescribed quality-assurance requirements independently. Questions that fail verification or expert review are corrected and reconsidered or rejected.

The resulting quality-assured bank contains academically approved but psychometrically uncalibrated questions.

### 4.3 Phase 3: Pilot Examinations and Psychometric Calibration

Academic correctness alone does not establish how a question will perform when administered to candidates. Empirical response data are therefore required to estimate its psychometric characteristics.

The proposed architecture uses controlled pilot examinations to obtain candidate responses to questions admitted to the quality-assured, uncalibrated bank. Such pilots may be supplemented by controlled practice sessions that provide feedback on question clarity and identify potential difficulties.

Pilot examinations must be designed to obtain response data suitable for statistical estimation. Questions are administered to appropriately selected candidate groups, and the resulting responses are analysed using a prescribed Item Response Theory (IRT) model [1].

For illustration, eight pilot sessions, each involving 100,000 candidates randomly allocated to 50 papers of 100 questions, would provide 80 million response opportunities. Consequently, 40,000 distinct questions could each receive approximately 2,000 response opportunities. Actual adequacy depends on participation, proficiency coverage and estimation uncertainty.

Under the three-parameter logistic (3PL) IRT model, the probability that a candidate with proficiency $\theta$ answers question $i$ correctly is given by

$$P_i(\theta) = c_i + \frac{1 - c_i}{1 + \exp\{-a_i(\theta - b_i)\}} \quad (4.1)$$

where:

- $a_i$ is the **discrimination parameter**, indicating how sharply the probability of a correct response changes with candidate proficiency;

- $b_i$ is the **difficulty parameter**, determining the position of the response curve on the proficiency scale;
- $c_i$ is the **pseudo-guessing parameter**, representing the limiting probability of a correct response at very low proficiency.

The proficiency variable $\theta$ is measured on a standardised scale, commonly chosen to have mean zero and unit variance in a reference population. Negative values represent proficiency below the reference mean, while positive values represent proficiency above it.

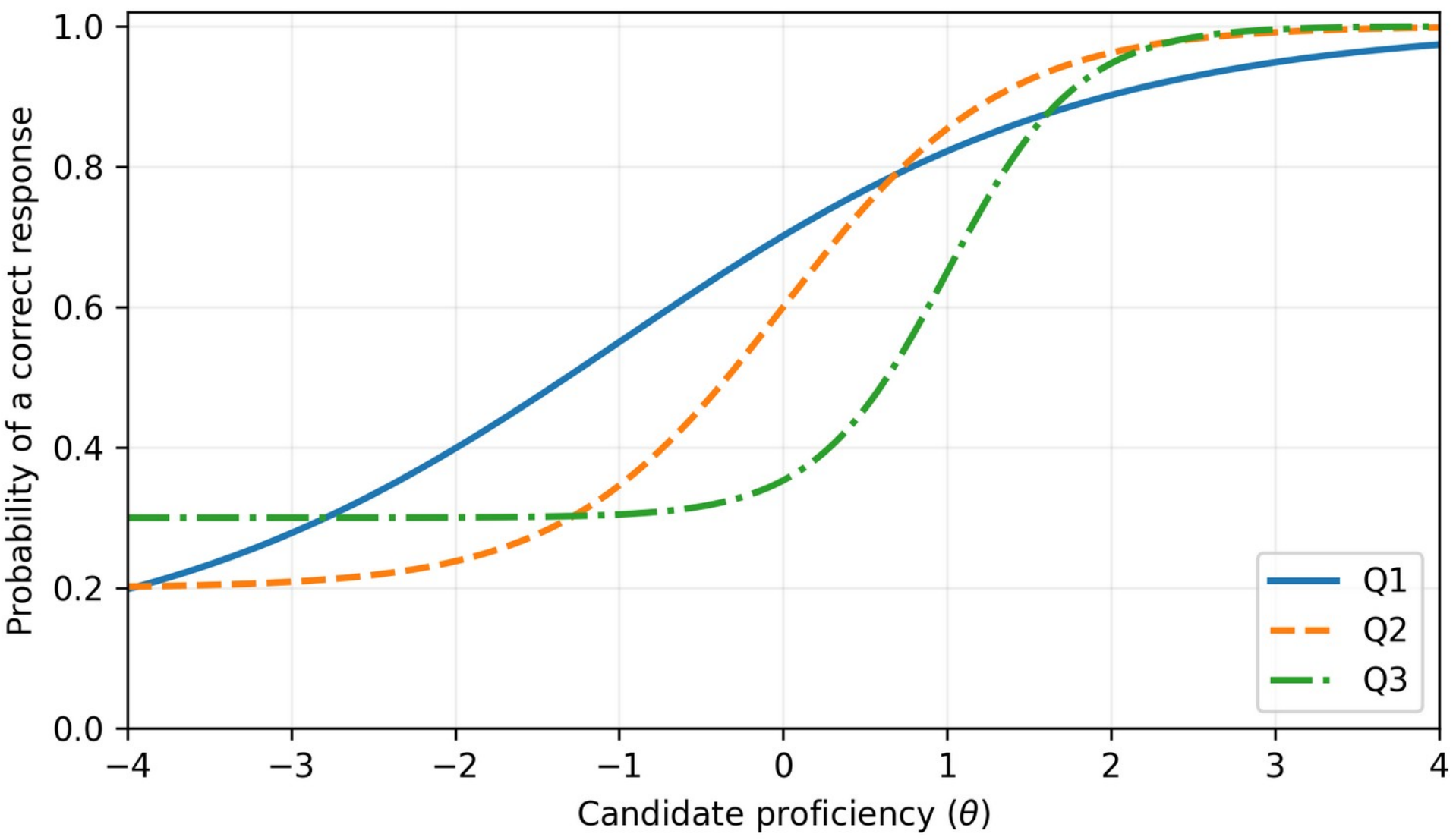

Figure 4.2. Item Characteristic Curves (ICCs) for three hypothetical questions with different discrimination, difficulty and pseudo-guessing parameters.

The parameters used for constructing the ICC curves are:

| Question | $a_i$ | $b_i$ | $c_i$ |
| --- | ---: | ---: | ---: |
| Q1 | 0.7 | –1.0 | 0.1 |
| Q2 | 1.5 | 0 | 0.2 |
| Q3 | 2.5 | 1 | 0.3 |

Q1 is relatively easy and has comparatively low discrimination. Q2 has intermediate difficulty and discrimination. Q3 is more difficult and has higher discrimination. The curves also illustrate different lower-asymptote probabilities.

The parameters are estimated from candidate responses rather than assigned. Statistical estimation procedures examine the pattern of correct and incorrect responses across questions and all candidates to identify parameter values that best explain the observed data.

Methods based on marginal maximum likelihood estimation may be used for this purpose [9]. The estimation process must also place the parameters on a defined proficiency scale and assess whether the estimated values are sufficiently reliable.

Calibration results are examined by psychometric specialists, with subject experts participating where unexpected statistical behaviour suggests possible academic problems.

The principal acceptance requirements include satisfactory model fit, sufficiently precise parameter estimates, appropriate discrimination and absence of significant academic or statistical anomalies. Questions that fail these requirements may undergo further review, revision and recalibration or may be withdrawn.

The resulting bank contains academically approved English-language questions with empirically estimated psychometric parameters, thus providing the basis for automated construction of comparable examination papers.

Following IRT calibration and approval by psychometric experts, only finally approved questions shall be included in the Operational Question Bank. Templates for which no finally approved question remains shall be excluded from the operational Template Repository. Consequently, every template available to the JIT assembly process will have at least one finally approved MCQ associated with it.

### 4.4 Common-Scale Linking Across Pilot Examinations

Pilot examinations shall be designed to obtain sufficiently large response datasets for reliable IRT calibration. Candidates should, as far as practicable, be randomly allocated to different pilot papers, with reasonably comparable proficiency distributions across participating cohorts. The estimated item parameters must be demonstrably expressed on a common proficiency scale. Where necessary, this may be achieved through the inclusion of common anchor questions in different pilot papers and the application of established IRT linking techniques [10]. Prior exposure to questions and candidate motivation should be considered when assessing the validity of calibration.

### 4.5 Multilingual Questions

The proposed architecture envisages initial psychometric calibration of English-language questions, followed by translation into Hindi and other prescribed Indian languages.

Requiring independent 3PL calibration of every translated question would create substantial practical difficulties. First, sufficiently large candidate-response samples may not be available for every question in every language. Second, language versions with different estimated parameter values would complicate the construction of examination papers intended to have comparable psychometric characteristics across multiple sessions and multiple languages.

We therefore propose an initial approach in which the calibrated parameters of the original English-language question are retained for its academically validated translations.

Thus, if an English-language question has parameters $\left(a_i, b_i, c_i\right)$, the same parameter values would initially be assigned to its approved Hindi and other language translations for purposes of examination-paper assembly. This ensures that the automated assembly process uses a common set of nominal psychometric parameters, regardless of the language in which a candidate takes the examination.

AI-assisted translation may be employed to prepare these language versions. Subject and language experts would verify them for accuracy of meaning, technical terminology, numerical information, answer options and intended level of reasoning.

However, retaining common parameters does not by itself establish that translated questions have identical empirical difficulty or discrimination. Differences in terminology, linguistic complexity or other characteristics may influence candidate responses.

Candidate responses would therefore be monitored across languages to identify translated questions exhibiting statistically significant differences in performance. Differential item functioning (DIF) analysis and related statistical methods may be employed for this purpose.

Such questions would be flagged for expert investigation and, where necessary, correction, further empirical evaluation or withdrawal from multilingual operational use.

This approach avoids requiring full independent calibration of every translated question while retaining a mechanism for detecting and addressing significant language-related differences in estimated IRT parameter values.

### 4.6 Maintenance and Periodic Recalibration of the Question Bank

The calibrated question bank must be maintained as a continuously managed resource rather than treated as a static collection of finally approved questions.

Each question should have a unique identifier and associated metadata, including curriculum classification, approved language versions, answer key, academic review status, psychometric parameters and calibration history. Version control is essential to ensure that changes to a question or its translation are recorded and that previously established academic and psychometric approvals remain traceable.

The bank would be expanded periodically through the three-phase development process described above. New questions would become eligible for operational use only after completing prescribed academic and psychometric checks.

Existing questions would also be subject to periodic review. Changes in curriculum, examination requirements or candidate performance may require modification, recalibration or withdrawal of individual questions. The operational Template Repository shall be updated accordingly to ensure that every retained template continues to have at least one operationally eligible MCQ associated with it.

### Effects of Prior Question Exposure

Public practice examinations and repeated pilot use may expose questions to substantial numbers of candidates. Such exposure is consistent with the proposed near-zero-secrecy architecture.

However, candidates who have previously encountered a question may answer it differently from candidates encountering it for the first time. Extensive prior exposure may therefore alter the effective difficulty and discrimination of individual questions.

If such changes are substantial, the previously estimated IRT parameters may no longer be reliable for constructing psychometrically comparable examination papers. Questions exhibiting significant changes must therefore be reviewed and, where necessary, recalibrated or withdrawn.

Student responses obtained during operational examinations may provide additional evidence concerning question performance. Such evidence can help identify changes in psychometric parameters, anomalous response patterns and questions requiring further investigation.

Psychometric calibration shall be treated as a continuing activity. As sufficient additional student-response data become available through controlled pilot examinations and operational examinations, the IRT parameters of individual questions should be re-estimated on a common proficiency scale and compared with their previously estimated values. Significant changes in parameter estimates, taking into account estimation uncertainty, shall be investigated, and the operational Question Bank updated following appropriate psychometric review.

For a national entrance examination conducted across multiple sessions, the approved set of IRT parameters used for determining the TARGET and assembling comparable examination papers shall ordinarily remain unchanged throughout the examination cycle. Subsequent recalibration and approved revisions shall be incorporated before the commencement of a subsequent examination cycle.

The question bank must contain a sufficiently large and diverse collection of calibrated questions to enable automated construction of examination papers satisfying prescribed syllabus coverage and psychometric requirements.

## 5. Educational Eligibility, Psychometric Comparability and Just-in-Time Assembly

Section 4 describes development, verification and calibration of the question bank. This section first establishes the educational eligibility of any assembled paper, independently of the number of examination sessions. For multiple-session examinations, it then introduces the additional requirement of psychometric comparability, selects a common reference paper (the TARGET), validates the procedure on independent samples, and describes just-in-time (JIT) assembly.

For national entrance examinations conducted across multiple sessions, candidates should, as far as practicable and subject to geographical, logistical and administrative constraints, be allocated to different sessions in a randomized manner so as to minimise systematic differences in the composition of participating cohorts. Such allocation would complement, rather than substitute for, the requirement of psychometric comparability of examination papers across sessions.

### 5.1 Psychometric characterisation of an examination paper

Let the calibrated bank contain N questions. Under the three-parameter logistic (3PL) item-response model, the probability of a correct response to item i at proficiency $\theta$ is [1]

$$P_i(\theta) = c_i + \frac{1 - c_i}{1 + \exp\{-a_i(\theta - b_i)\}} \quad (5.1)$$

Here $a_i$ is discrimination, $b_i$ difficulty, and $c_i$ pseudo-guessing. Parameters must be calibrated and linked to a common proficiency scale. For a K-item paper S, its Test Characteristic Curve (TCC) and Test Information Function (TIF) are

$$T_S(\theta) = \sum_{i \in S} P_i(\theta) \quad (5.2)$$

$$I_S(\theta) = \sum_{i \in S} \frac{a_i^2 [P_i(\theta) - c_i]^2 [1 - P_i(\theta)]}{(1 - c_i)^2 P_i(\theta)} \quad (5.3)$$

The information sum assumes local independence: conditional on a candidate’s proficiency $\theta$, responses to different questions are treated as statistically independent. This assumption permits individual item information to be added to obtain information for the complete paper. TCC describes expected correct responses ($0 \le T_S(\theta) \le K$); TIF describes measurement precision. Papers with similar TCCs can nevertheless have different information profiles.

The TCC represents the expected number of correct answers and not necessarily the expected marks awarded under the prescribed marking scheme. Where the marking scheme distinguishes between incorrect and unanswered responses, comparability of TCCs does not necessarily imply comparability of expected awarded marks. The implications of such marking schemes shall be examined during empirical validation.

### 5.2 Reference proficiency and evaluation grid

For a given examination, a Psychometric and Examination Experts Group (PEEG) specifies the proficiency region relevant to educational suitability and, where needed, cross-session comparability. To explore attainable combinations, PEEG may designate a reference proficiency $\theta^{¿}$ and a grid $\Theta$. In the illustrative experiment:

$$\theta^{¿} = 1.0; \Theta = \{0, 0.5, 1.0, 1.5, 2.0\} \quad (5.4)$$

Thus, each paper is represented by TCC and TIF values at all five grid points. Formal eligibility and comparability checks below apply at every point in $\Theta$. Continuous-curve guarantees between grid points are not asserted.

### 5.3 Educational eligibility of examination papers

PEEG specifies a TCC upper bound $X_j$ and a TIF lower bound $Y_j$ for each grid point $\theta_j$. A structurally valid candidate paper *S* is educationally eligible precisely when all ten inequalities hold:

$$T_S(\theta_j) \le X_j \wedge I_S(\theta_j) \ge Y_j, j = 1, \ldots, 5 \quad (5.5)$$

This criterion is identical for single-session and multiple-session examinations. It involves no TARGET and no comparison between different papers. A single upper TCC bound does not exclude excessively difficult papers; PEEG may add lower TCC bounds if warranted. We retain the simpler upper-bound formulation in this paper.

### 5.4 Determination of the PEEG eligibility region

The following exploratory procedure can assist PEEG in setting grid-specific eligibility limits:

1. Generate $M$ structurally valid $K$-question discovery papers from the calibrated question bank, respecting the applicable content requirements.
2. Compute each paper’s TCC and TIF at all $\theta_j \in \Theta$.
3. Inspect the TCC–TIF dot-plot of the M candidate papers at $\theta^{¿}$ only to understand attainable combinations; the dot-plot supports exploration but does not by itself establish eligibility. See Figure 5.1 below, where the horizontal axis represents the TCC (expected number of correct answers), and the vertical axis represents the TIF (test information), both evaluated at $\theta^{¿}$.
4. Examine the corresponding distributions at the remaining grid points and specify the five $X_j$ and five $Y_j$ bounds.
5. Refine the bounds, if necessary, in light of educational suitability and the number of papers passing all grid-point conditions.
6. Identify the eligible set $E$ among the $M$ discovery papers and record its size $M_E$.

$$E = \{ S \in P : T_S(\theta_j) \leq X_j \wedge I_S(\theta_j) \geq Y_j \text{ for every } j \} \quad (5.6)$$

7. Here $P$ denotes the collection of $M$ structurally valid $K$-question papers generated for discovery; each paper is a set of $K$ distinct questions sampled from the calibrated bank under the specified content constraints. The empirical eligibility fraction is $M_E / M$. The bounds are educational choices of PEEG.

### 5.5 Comparability in multiple-session examinations

If different papers are administered in multiple sessions, each paper must be eligible, but eligibility alone does not guarantee comparability. Comparing every pair of n papers entails $n(n-1)/2$ comparisons, requiring $O(n^2)$ computation. Comparing each paper to a common reference R, called the TARGET, requires n comparisons, or $O(n)$ computation. The TARGET is an actual eligible K-item paper, though it need not itself be administered. The proposed common-reference comparison and TARGET-selection procedure adapts the broader idea of psychometrically constrained test assembly [11].

### 5.6 Distance measures and comparability tolerances

To compare two papers S and R, define distances using their TCC and TIF over the entire grid:

$$D_T(S; R) = \max_{\theta \in \Theta} \left| T_S(\theta) - T_R(\theta) \right| \quad (5.7)$$

$$D_I(S; R) = \max_{\theta \in \Theta} \frac{\left| I_S(\theta) - I_R(\theta) \right|}{I_R(\theta)} \quad (5.8)$$

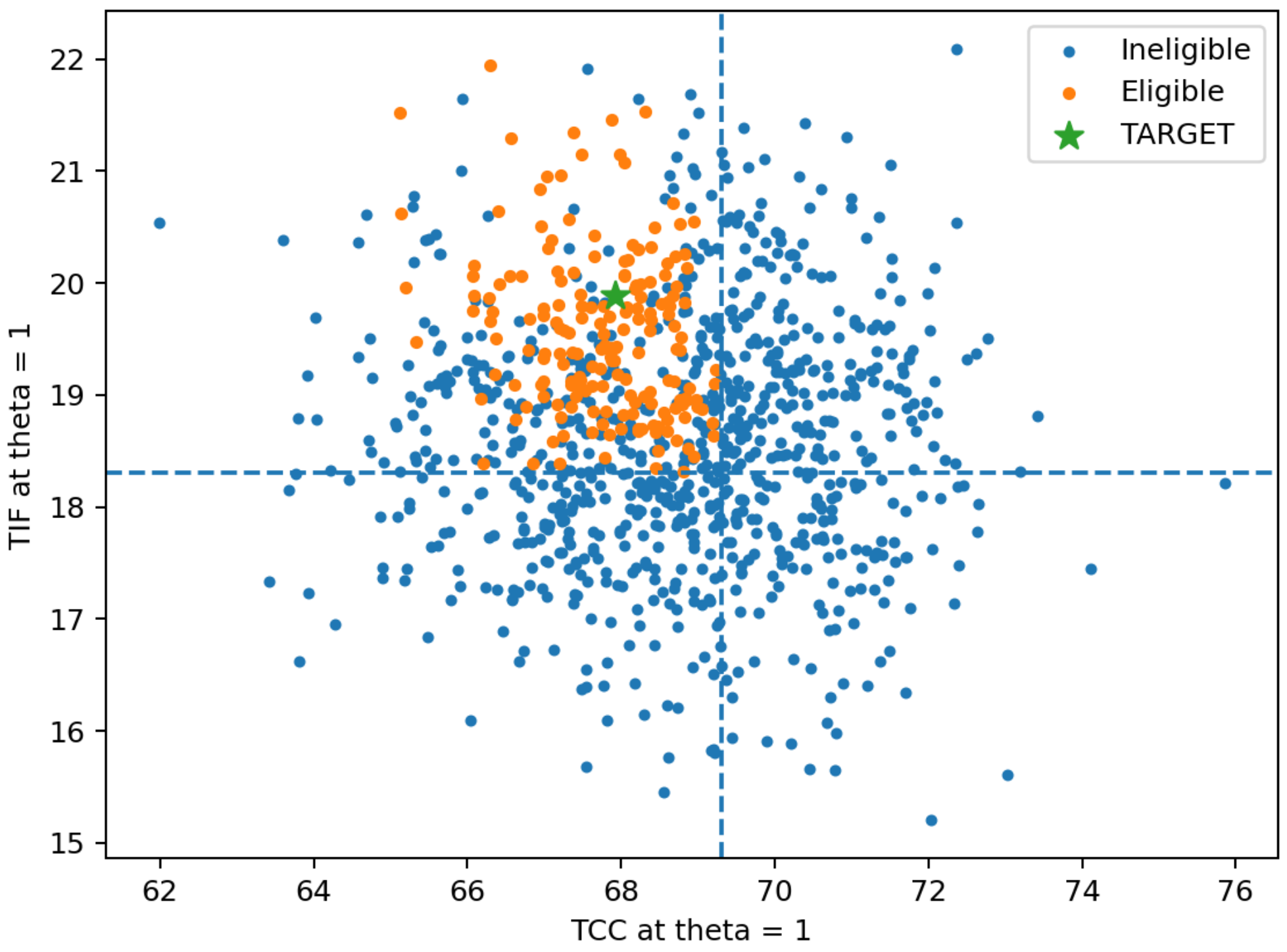

Figure 5.1. Actual discovery-paper dot-plot at $\theta^{¿} = 1$; eligibility highlighting reflects all ten grid-point inequalities.

The information denominator is assumed positive. PEEG specifies tolerances $\varepsilon_T$ and $\varepsilon_I$. An eligible paper $S$ is comparable to $R$ if $D_T(S;R) \le \varepsilon_T$ and $D_I(S;R) \le \varepsilon_I$. Illustrative tolerances are $\varepsilon_T = 1$ expected correct answer and $\varepsilon_I = 0.10$; these are not standards established for JEE or NEET.

As a consequence, if eligible papers $A$ and $B$ both meet the TARGET tolerances, then at every grid point $|T_A - T_B| \le 2\varepsilon_T$ and $|I_A - I_B| / I_R \le 2\varepsilon_I$. These are pairwise bounds relative to the common reference; they do not imply identical papers.

## 5.7 Selection of the TARGET by maximum eligible neighbours

### Algorithm 5.1. Selection of TARGET based on Maximum Eligible Neighbours

1. For each educationally eligible reference candidate $R$, determine the number of other eligible papers satisfying both full-grid comparability tolerances, viz.:

$$N(R) = \sum_{\substack{S \in E \\ S \ne R}} 1\{D_T(S;R) \le \varepsilon_T \wedge D_I(S;R) \le \varepsilon_I\} \quad (5.9)$$

2. Determine the eligible reference candidate $R^*$ that maximises the number of educationally eligible neighbours, viz. or

$$R^{¿} \in \underset{R \in E}{\arg\max}\, N(R) \quad (5.10)$$

   Designate this eligible candidate $R^*$ as the **TARGET**. If several candidates tie, any one may be selected.

The fraction, $N(R^{¿})/(M_E - 1)$, represents the proportion of other educationally eligible discovery papers that are comparable to the selected TARGET. Since the TARGET was selected from amongst the $M$ discovery papers specifically to maximise the number of comparable eligible papers, this fraction may be different when a fresh set of papers is generated and considered. It is therefore necessary to independently estimate the corresponding fraction using a new set of randomly generated papers. This is discussed in Section 5.9.

## 5.8 Reproducible exploratory synthetic-bank simulation

### *5.8.1 Experimental setup and grid-specific eligibility*

A 10,000-item synthetic bank was generated with independent 3PL parameters $a \sim Uniform(0.6, 1.8)$, $b \sim Normal(0.5, 1.0)$, and $c \sim Uniform(0.12, 0.25)$. Papers contain $K = 100$ uniformly sampled items without replacement within each paper. The random generator was NumPy default_rng with seed 20261106. The experiment uses $M = 1000$ discovery papers.

The grid $\Theta$ is as in (5.4), with $\varepsilon_T = 1$ and $\varepsilon_I = 0.10$. Subject, chapter and question-exposure restrictions were not modelled.

For illustration only, at each grid point $\theta_j$ we calculated TCC and TIF values for all 1,000 discovery papers. The TCC upper bound $X_j$ was chosen as the 65th percentile of their TCC values, and the TIF lower bound $Y_j$ as the 35th percentile of their TIF values. For example, at $\theta$ = 1 the bounds were X = 69.313 and Y = 18.305. The 65th-percentile TCC is the value at or below which approximately 65% of the discovery-paper TCC values lie at that grid point; the 35th-percentile TIF is the value at or below which approximately 35% of their TIF values lie. A paper was eligible only if it satisfied both bounds at all five grid points. These bounds were then frozen before TARGET selection and validation. They are not educationally justified PEEG recommendations.

Table 5.1. Illustrative TCC upper bounds and TIF lower bounds at the five proficiency grid points.

| Proficiency, $\Theta_j$ | TCC upper limit, $X_j$ | TIF lower limit, $Y_j$ |
| ---: | ---: | ---: |
| 0 | 51.118 | 16.31 |
| 0.5 | 60.296 | 18.354 |
| 1 | 69.313 | 18.305 |
| 1.5 | 77.446 | 16.196 |
| 2 | 84.138 | 12.987 |

Applying all ten constraints, viz. inequality (5.5), left 185 eligible discovery papers out of 1000 (18.50%). Figure 5.1 shows the actual discovery scatter at $\theta^{¿}$ = 1, highlighting papers that pass the complete grid, not merely the two displayed bounds.

### *5.8.2 TARGET selection and acceptance envelopes*

Among the 185 eligible discovery papers, the maximum-neighbours algorithm selected discovery paper numbered 38, with 119 other eligible papers satisfying both full-grid tolerances. The discovery conditional neighbour fraction was $119/184$ = 64.67%.

Figures 5.2 and 5.3 plot the actual selected TARGET curves at the five grid points, together with their TCC and TIF acceptance envelopes. Connecting lines and shaded regions aid visualisation; acceptance is tested at all discrete grid points.

## 5.9 Independent validation of the selected TARGET

Fix $R^{¿}$ and the PEEG bounds before generating an independent validation sample of V structurally valid papers. Let $V_E$ denote the number passing all ten eligibility constraints, viz. equation (5.5), and $V_{EC}$ the number additionally comparable to $R^{¿}$ at every grid point. Then

$$\hat{p}_E = \frac{V_E}{V}; \hat{p}_C = \frac{V_{EC}}{V_E}; \hat{p}_{usable} = \frac{V_{EC}}{V} = \hat{p}_E \hat{p}_C \quad (5.11)$$

Here $\hat{p}_C$ is conditional on eligibility; $\hat{p}_{usable}$ is the yield of unrestricted random assembly for multiple-session use. For single-session examinations, the corresponding yield is $\hat{p}_E$.

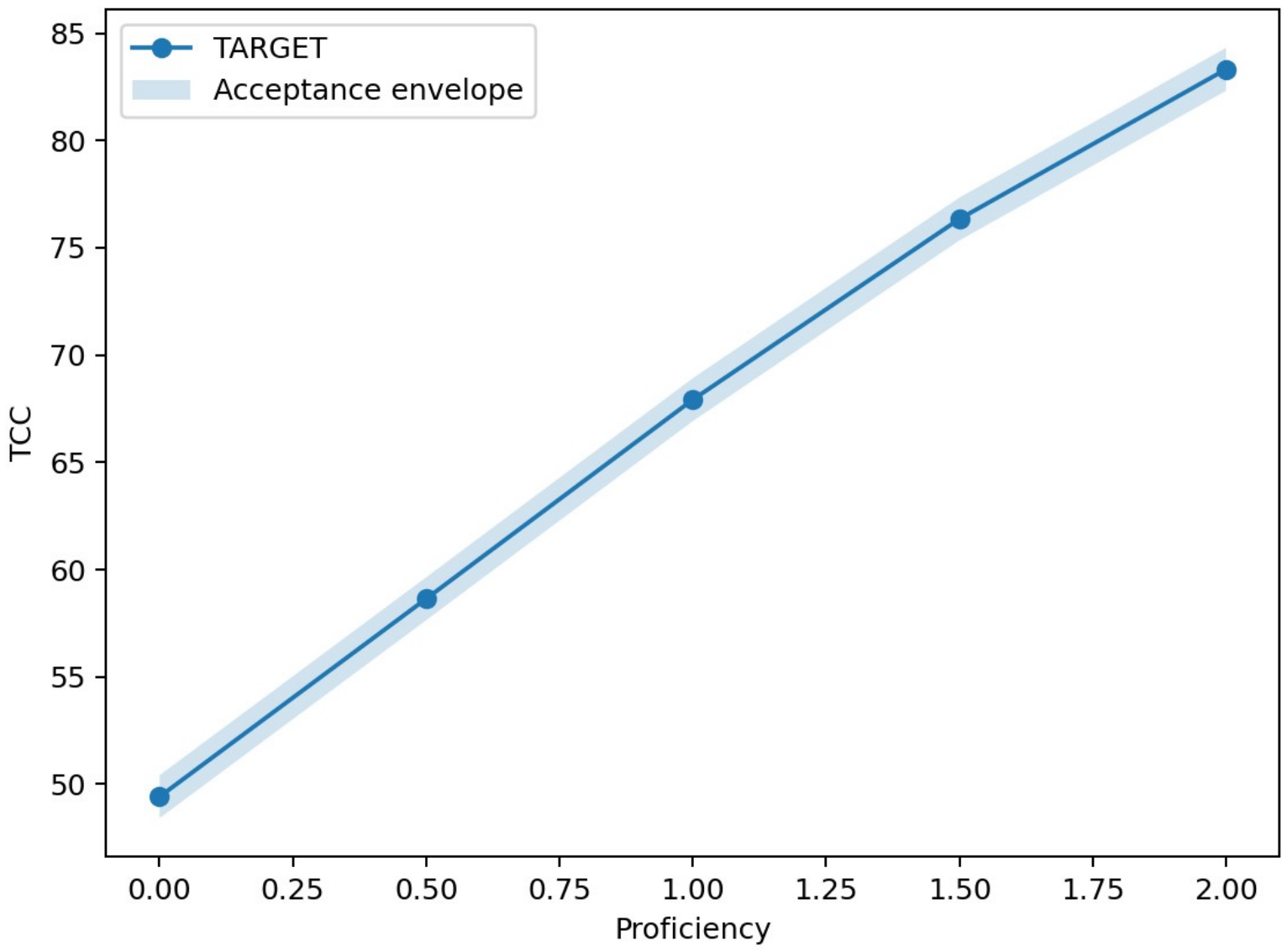

Figure 5.2. Selected TARGET TCC and ±1 expected-answer envelope.

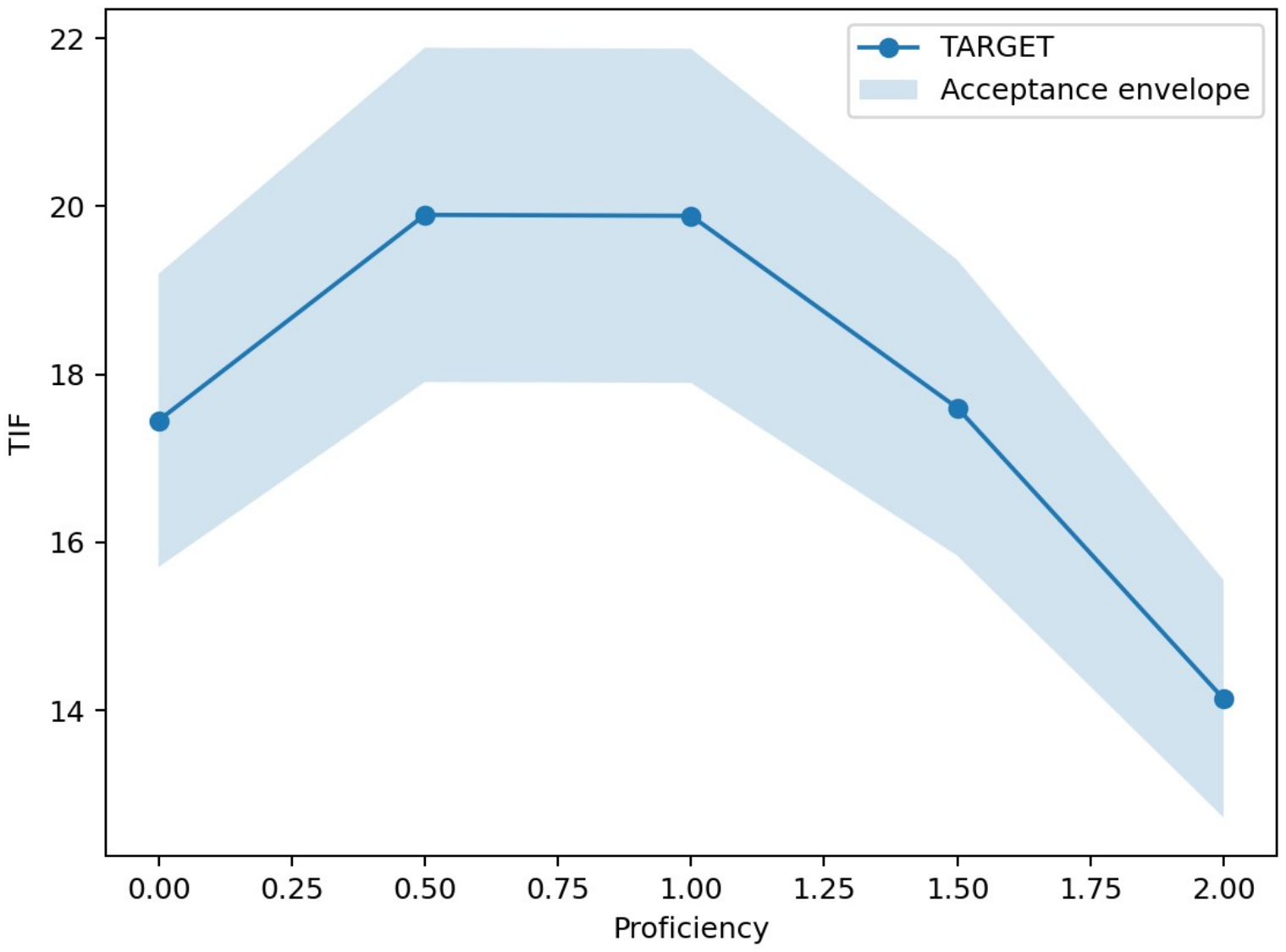

Figure 5.3. Selected TARGET TIF and ±10% relative-information envelope.

Using the same fixed eligibility bounds, the TARGET and tolerances, 10,000 new papers were generated independently. The observed counts and fractions are:

Table 5.2. Independent validation results for the fixed TARGET.

| Validation measure | Result |
| --- | --- |
| Generated papers | 10,000 |
| PEEG-eligible papers | 1,942 |
| Eligible and TARGET-comparable | 1,155 |
| Eligibility fraction $\hat{p}_E$ | 19.42% |
| Conditional comparability $\hat{p}_C$ | 59.47% |
| Overall usable yield $\hat{p}_{usable}$ | 11.55% |

The independent validation exercise yielded an estimated educational eligibility probability of 19.42%. Among educationally eligible papers, 59.47% were comparable to the selected TARGET, resulting in an overall usable yield of 11.55% for multiple-session examinations.

For single-session examinations, the estimated usable yield is 19.42%, since TARGET comparability is not required. Assuming independent assembly attempts with a stable acceptance probability, the expected number of attempts to obtain a usable paper is approximately 5.15 for a single-session examination and 8.66 for a multiple-session examination. These are expectations, not guarantees or upper bounds.

These are Monte Carlo results for one synthetic bank and one explicitly chosen set of illustrative eligibility bounds. They do not estimate actual JEE/NEET operational acceptance rates.

### 5.10 Just-in-time assembly and acceptance of operational papers

Well before the examination, PEEG fixes the educational bounds, TARGET and comparability tolerances. Shortly before each session:

**Algorithm 5.2. Just-in-Time Assembly and Acceptance of Operational Examination Papers**

1. Generate a structurally valid *K*-question paper *S* using the selection procedure in Steps 1–7 of Algorithm 5.3, and check eligibility tests (5.5).
2. If any eligibility test (5.5) fails, reject *S* and return to step 1 above.
3. If paper S passes eligibility, check both TARGET acceptance conditions at every grid point, viz.:

$$T_{R^{¿}}(\theta_j) - \varepsilon_T \le T_S(\theta_j) \le T_{R^{¿}}(\theta_j) + \varepsilon_T, j = 1, \ldots, 5 \quad (5.12)$$

$$(1 - \varepsilon_I) I_{R^{¿}}(\theta_j) \le I_S(\theta_j) \le (1 + \varepsilon_I) I_{R^{¿}}(\theta_j), j = 1, \ldots, 5 \quad (5.13)$$

4. If either condition (5.12) or (5.13) fails at any grid point, reject paper *S*, and return to step 1 above.
5. If paper S passes both TARGET comparability conditions, (5.12) and (5.13), re-confirm S satisfies the required question-count and curriculum constraints. Paper *S* may be administered.

Note: For a single-session examination, only educational eligibility and structural checks are required; TARGET comparability conditions, (5.12) and (5.13), are not required to be checked.

### 5.11 Operational preparation and limitations

Operational implementation requires advance calibration, common-scale linking, PEEG approval of the bounds, TARGET discovery and independent validation, and precomputation of item probabilities and information at the grid points.

The simulation illustrates the proposed procedures for educational eligibility, TARGET selection and psychometric comparability, but does not establish operational fairness. Establishing such fairness requires empirical validation using actual candidate-response data, as discussed in Section 10.2.

### 5.12 Confidentiality of Psychometric Information

Although the question bank, including the questions, answers and explanations, is publicly accessible, the calibrated IRT parameters $(a_i, b_i, c_i)$ associated with individual questions are treated as confidential operational information. Similarly, the numerical values of the educational eligibility constraints, the TARGET characteristics used for multi-session comparability, and the associated tolerances are protected against unauthorised access. Disclosure of these values could reveal information about the intended psychometric characteristics of examination papers and facilitate attempts to predict or manipulate the assembly process. The mathematical methodology, including the definitions of TCC, TIF and the criteria for educational eligibility and comparability, remains public. The mechanisms for protecting these operational parameters, together with other long-term and short-lived secrets, are discussed in Section 7.

## 5.13 Randomised Assembly of Candidate Examination Papers

The Just-in-Time (JIT) assembly process proposed here constructs a candidate examination paper by randomly selecting $K$ distinct question templates from an operational pool containing $N_T$ approved templates. Each template belongs to a specified topic or chapter and forms the basis for one or more approved question variants, resulting in a total of $N_Q$ approved questions. No template is selected more than once, and no more than $L$ templates are selected from any one topic. An earlier proposal for JIT assembly is documented in [2, 4].

Random selection uses a cryptographically secure deterministic random-bit generator, specifically CTR_DRBG, as standardised in NIST SP 800-90A [12]. The proposed selection procedure is as follows.

### Algorithm 5.3. Randomised Selection of Templates and Questions

Step 1 — Obtain fresh, unpredictable entropy from an approved cryptographically secure randomness source. Use the entropy and all required instantiation inputs to instantiate a new CTR_DRBG instance for this assembly attempt.

Step 2 — Create two initially empty lists, $ListT$ and $ListQ$, to hold the selected template IDs and question IDs, respectively. Initialise $Count(h)=0$ for every topic $h$.

Step 3 — Use the next pseudorandom output from CTR_DRBG to generate a uniformly distributed index between $1$ and $N_T$, and identify the corresponding template $T$ from the approved template pool.

Step 4 — Check whether the identified template satisfies both conditions: $T \notin ListT$ and $Count(h)<L$. Here $h$ denotes the topic associated with template $T$. If either condition fails, reject $T$ and return to Step 3.

Step 5 — Append $T$ to $ListT$ and increment $Count(h)$ by one.

Step 6 — Repeat Steps 3–5 until exactly $K$ distinct templates have been accepted and appended to $ListT$.

Step 7 — For each template $T$ in $ListT$, use the next pseudorandom output from the same CTR_DRBG instance to select one of its approved question variants. Append the corresponding question ID to $ListQ$.

Step 8 — The resulting $ListQ$, consisting of $K$ selected questions, constitutes a candidate examination paper. Subject this paper to the educational eligibility and, where applicable, TARGET comparability tests described earlier in Section 5.10. If the candidate paper fails either test, reject it and initiate a new assembly attempt from Step 1, instantiating a new CTR_DRBG with fresh, unpredictable entropy. Discard the previous generator instance.

Step 9 — Once the candidate paper passes the applicable eligibility and TARGET comparability checks, securely retain the successful attempt’s complete CTR_DRBG instantiation inputs, generator configuration, algorithm version, ordered input-bank snapshot, applicable assembly criteria and resulting $ListT$ and $ListQ$ for independent reproduction. Protection and procedural audit requirements are described in Section 7.2.

The randomised template and question selection procedure may also be used for assembling practice and pilot examination papers, with appropriate modifications to maximise question-bank coverage. For papers containing uncalibrated questions, the IRT-based educational eligibility and TARGET-comparability conditions are not applied.

For actual examinations, JIT assembly is performed with replacement across examination sessions: questions used in an earlier session remain eligible for selection in subsequent sessions.

Note: Let $N_h$ be the number of approved templates in topic $h$. The operational pool must satisfy $\sum_h min(N_h, L) \geq K$. Under the stated constraints (one topic per template and a common topic cap), this ensures that an eligible template remains available whenever fewer than $K$ templates have been selected. Additional structural constraints would require a separate feasibility check.

## 6. Secure Distribution of Examination Papers

Once the just-in-time (JIT) assembly described in Section 5 is complete, the Central Server must deliver the examination paper to authorised examination centres in time for the scheduled session. Centres can receive and verify the encrypted package in advance. They can open it only after the scheduled release and then administer the examination over their local networks.

### 6.1 Network Infrastructure at the Central Site and Examination Centres

The Central Server operates within a protected local area network (LAN) and distributes the paper to 1,000 or more examination centres. Each centre has a separate examination LAN with a gateway, a compute server (the Edge Server) and tablets for candidates to take the examination. Figure 6.1 shows the links between sites. Public-facing web services and the development facility are separate from the examination network.

The central site and each examination centre should have primary and backup Internet connections using independent providers. Examination centres connect during scheduled windows to receive the encrypted paper and later to upload encrypted candidate response records. Once a centre has received and verified the encrypted package, it can disconnect from the Internet and administer the exam over its LAN, provided required resources are available locally.

A central disaster recovery site (DRS), maintaining synchronised operational state, takes over paper assembly, distribution and collection of candidate response records if the primary central site fails. Each examination centre also hosts a backup Edge Server that can take over if the primary Edge Server fails and resume each candidate’s session after recovering student responses already saved.

Each candidate uses a single-purpose touchscreen tablet that runs one application on a locked-down operating system. The tablet, with no secondary storage, uses an interface, such as Wi-Fi, to communicate with the designated Edge Server only. The server sends one question at a time and records each response.

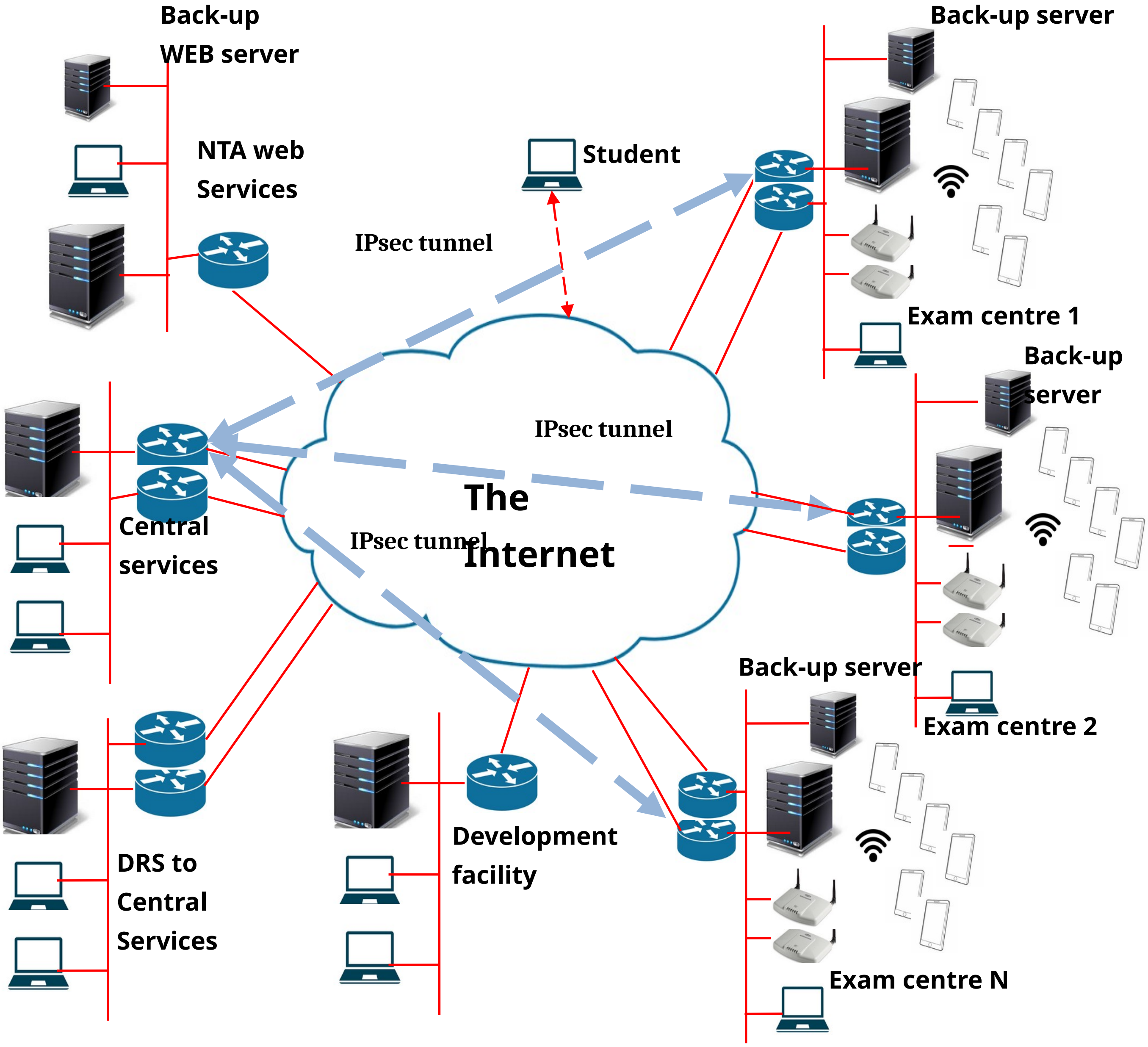

Figure 6.1. Network infrastructure and gateway-to-gateway IPsec tunnels.

## 6.2 Secure Packaging and Scheduled Release of the Examination Paper

After assembly, the Central Server encrypts the paper with a fresh AES key using an authenticated encryption scheme such as AES-GCM (NIST SP 800-38D). It then encrypts the AES key separately for each authorised Edge Server using that server’s authenticated RSA public key and RSA-OAEP (RFC 8017, §7.1). Each centre receives the same encrypted paper together with its own encrypted copy of the AES key [13, 14].

The Central Server digitally signs a manifest for each centre. The manifest binds the encrypted paper and the wrapped AES key to the examination ID, session ID, centre ID and release date and time. The Edge Server verifies the signature using a trusted copy of the Central Server’s public key and checks the package against the current authorised examination, session, centre and version. If the same package arrives again, the Edge Server may acknowledge receipt again while leaving the accepted copy and its release status unchanged. The Central Server’s private signing key must be protected against disclosure or unauthorised use. Each Edge Server must protect the Central Server’s public key against substitution.

Once the encrypted paper and all required key envelopes have been produced, the Central Server clears the plaintext AES key from its working environment. The Edge Server can verify and store the package before release. At the scheduled release time, the vault permits use of the Edge Server’s RSA private key if the required quorum under Shamir’s secret sharing [15] is met. The vault enforces a condition on time of release separately from the quorum. The vault shall enforce the release-time restriction using a protected time source independent of the Edge Server's operating-system clock and capable of operating without network connectivity. Unauthorised adjustment or resetting of this time source should not permit premature use of the private decryption key.

The Edge Server then recovers the AES key, decrypts the paper and makes it available to the local examination service. This is illustrated in Figure 6.2.

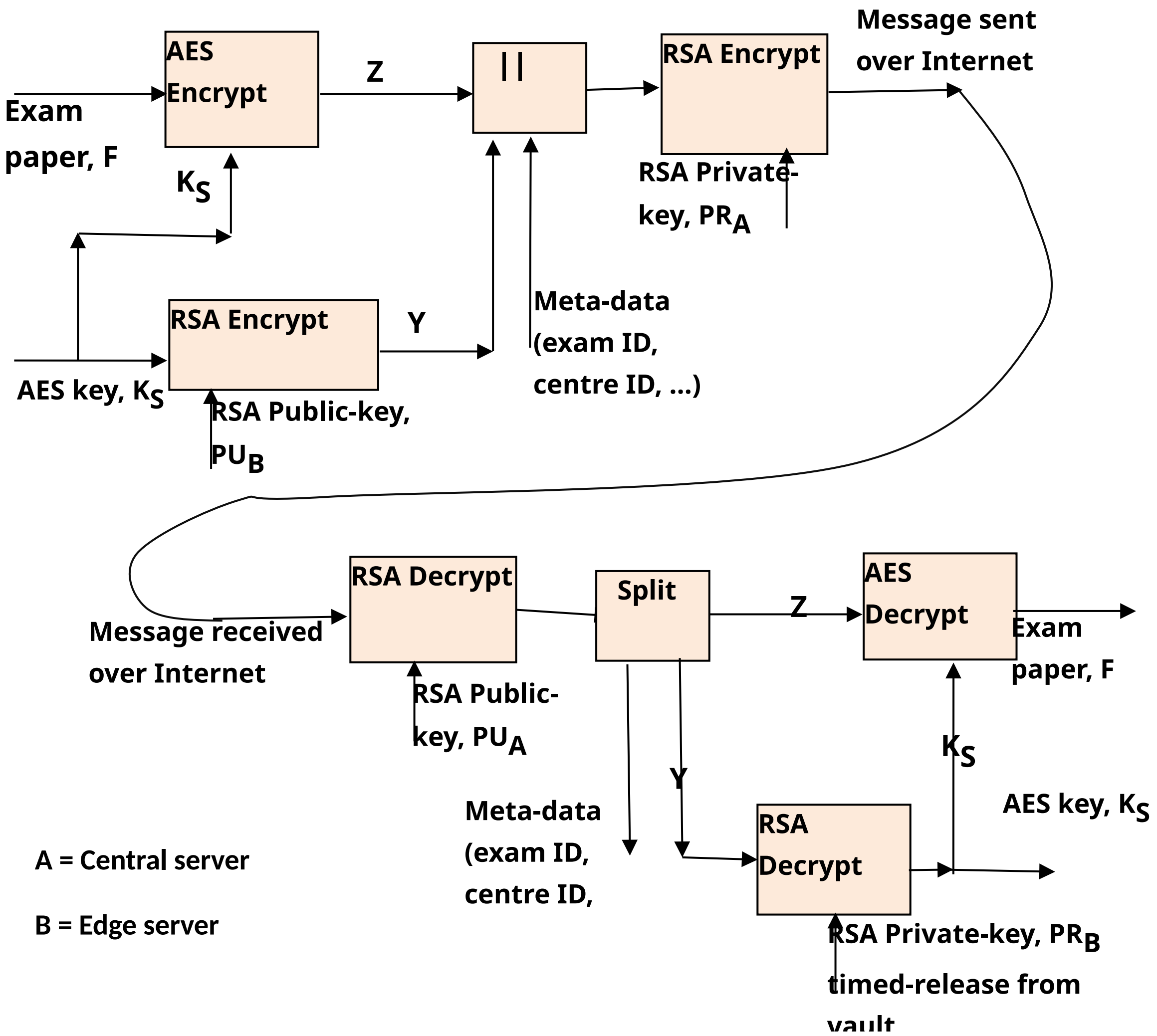

Figure 6.2. Encryption, authentication and controlled release of the examination paper. The central “RSA Encrypt” and corresponding “RSA Decrypt” labels represent digital signing and signature verification.

### 6.3 Secure Transmission Using Mutual TLS and IPsec

The Central Server and each Edge Server use TLS 1.3 with mutual certificate authentication (mTLS). This authenticates both endpoints and ensures confidentiality and integrity of data in transit that includes the encrypted examination paper, delivery acknowledgements and candidate response records [16].

Traffic between the central LAN and each examination LAN must pass through a gateway-to-gateway IPsec tunnel. IPsec is mandatory on both primary and backup links. The gateways authenticate each other using IKEv2 and use IPsec Encapsulating Security Payload (ESP) in tunnel mode to protect traffic between the sites. Gateway firewall rules restrict traffic to authorised peers and permitted routes and services, keeping direct Internet traffic out of the protected examination LANs. IPsec terminates at the gateways, or routers, while mTLS terminates at the servers. [17, 18]

Gateways can filter unwanted traffic and limit excessive connection attempts. IKEv2 cookies help limit the resources spent on unverified tunnel requests. If an attack fills the Internet link, the Internet service provider needs to filter the traffic before it reaches the site. A backup link provides another delivery path.

Communication between candidate tablets and the designated Edge Server shall be cryptographically protected against unauthorised disclosure, modification and replay. Following candidate authentication, each candidate's interactions with the Edge Server shall be securely associated with her authorised examination session.

### 6.4 Temporary Keys for Secure Communication

The Central Server and each Edge Server derive short-lived keys to protect their TLS connection. The gateways independently derive keys to establish and operate the IPsec tunnel. Each endpoint must protect its keys while they are in use and clear them when they are retired. Section 7 describes how these keys, the longer-lived credentials and other examination secrets are protected.

## 7. Protection and Management of Operational Secrets

The proposed architecture makes questions, answers, templates, assembly methods and network design public. A limited set of operational information nevertheless requires confidentiality and protection against alteration. This section identifies that information, its required protection period and the proposed safeguards. Standard cryptographic key management should follow established industry practice; the examination-specific arrangements require more explicit treatment.

### 7.1 Inventory, Lifetime and Protection of Operational Information

Table 7.1 identifies the assets requiring protection, the duration and nature of protection, and the proposed safeguards.

Table 7.1: Safeguards proposed to protect long-term and short-lived assets.

| Asset | Protection period | Protection required | Safeguards proposed |
| --- | --- | --- | --- |
| IRT parameters (a, b, c), eligibility limits, TARGET values and tolerances | While operational; superseded versions only as long as needed for audit | Confidentiality, integrity (protect approved versions against unauthorised substitution and rollback), and controlled access and changes | Encrypt stored values (e.g., AES-GCM); keep encryption key in controlled vault; threshold approval for exceptional disclosure or recovery. |
| JIT seed and reproducibility record (generator configuration, ordered bank snapshot, constraints, ListT/ListQ and accepted paper) | Throughout the prescribed retention period, before and after examination administration | Confidentiality, integrity (deletion, substitution), and reproducibility throughout retention | Encrypt audit record (e.g., AES-GCM); protect vault-held key; require multi-person approval for exceptional audit access. |
| Central Server paper- | While credential | Confidentiality and | Vault-mediated authorised |
| signing private key | remains authorised | control over signing operations | signing; avoid routine export of private key. |
| Central Server public verification key held by Edge Servers | While corresponding credentials remain authorised | Integrity/authenticity of public verification key | Protect trusted verification-key against substitution. |
| Edge Server private paper-decryption key | While corresponding credentials remain authorised | Confidentiality and timed use of Edge private decryption key | Securely store Edge private decryption key and restrict its use to timed release and threshold authorization. |
| TLS/IPsec authentication private keys and certificates | While credentials remain valid | Private-key confidentiality; certificate and public-key authenticity/integrity | Established PKI and industry-standard key management. |
| TLS 1.3 and IKEv2/IPsec temporary traffic keys | While the corresponding connection or security association uses them | Confidentiality and restricted access | Use standard TLS/IPsec implementations to derive, use and retire keys automatically. |
| Paper-encryption AES key and per-centre encrypted key envelopes | Confidentiality throughout its lifetime (from generation to authorised release and destruction) | Confidentiality of key and integrity of envelopes and metadata | Edge-server private key used for decrypting AES key to be held in vault, and subject to timed release based on multi-person threshold-authorisation. |
| Edge Server private signing keys for SRRs and centre-level result files | While credentials remain valid | Private-key confidentiality; certificate and public-key authenticity, integrity | Vault-mediated authorised signing; established key-management practice |
| Candidate responses, signed SRRs and consolidated result records | Throughout, from initial recording post examination to prescribed retention period | Confidentiality, integrity, authenticity and controlled access | Protected storage, restricted access, digital signatures and authenticated encrypted transmission |

### 7.2 Confidential Psychometric Information and JIT Audit Records

Questions, solutions and the mathematical definitions of IRT, TCC and TIF remain public. Operational item-level calibration parameters, eligibility limits, TARGET characteristics and tolerances remain confidential to reduce the risk of anticipating or exploiting the selection criteria. Their integrity is equally important: unauthorised changes could alter the psychometric properties of an assembled paper. The current data may be encrypted using authenticated encryption such as AES-GCM, with the encryption key held in an access-controlled vault. Routine access by the authorised assembly software should not require repeated human intervention; exceptional disclosure or recovery may require approval by multiple custodians. AES-GCM and key-management safeguards are described in [13, 19].

For independent reproduction of the accepted examination paper, the system retains the complete CTR_DRBG instantiation inputs associated with the successful assembly attempt, the exact generator and assembly specifications, the ordered snapshot of eligible templates and question variants, topic limits, applicable educational eligibility criteria, TARGET specifications and comparability tolerances, and the resulting $ListT$ and $ListQ$. The complete audit record must remain confidential and protected against unauthorised alteration both before and after examination administration, throughout the prescribed retention period. Authenticated encryption, such as AES-GCM, shall provide confidentiality and integrity protection; additional safeguards shall protect against deletion, substitution and rollback. Encryption keys shall be maintained under controlled access, with multi-person authorisation for exceptional audit access. A separate tamper-evident attempt log shall record the sequence of candidate-paper assembly attempts, their outcomes, and whether rejection resulted from educational eligibility failure or TARGET comparability failure. The TARGET specifications, tolerances and applicable assembly criteria shall be fixed and cryptographically committed to before random assembly begins. The assembly algorithm itself remains public. The proposed safeguards draw upon established random-bit generation, authenticated encryption and key-management mechanisms [12, 13, 19].

### 7.3 Long-Term Cryptographic Keys and Vault-Based Protection

A secure vault provides protected storage of cryptographic secrets and permits their use only under defined authorisation conditions. Its implementation must protect both the secrets and the mechanisms governing their use against unauthorised access, modification and circumvention, including by privileged system administrators. The choice of underlying hardware and software technologies is left to the implementation design [19].

The Central Server signs the examination-paper package using its private signing key. This key must be protected against both theft and unauthorised signing. Accordingly, the vault should permit signing only through an authorised operation, rather than routinely releasing a reusable plaintext private key. Each Edge Server verifies the signature using the Central Server’s corresponding public verification key, whose authenticity and integrity must be protected against substitution. Separately, each Edge Server has its own private key for decrypting the paper-encryption key envelope. That decryption key requires secure storage and timed release described in Section 6 [19].

Public verification keys and certificates need authenticity and integrity, not confidentiality. Private authentication keys used by TLS and IPsec require protection against disclosure. Established public-key infrastructure and key-management practice are appropriate for these functions [19].

Where several independent approvals are desired, Shamir’s Secret Sharing (SSS) [15] can require a threshold of custodians to cooperate before a protected secret is recovered. SSS does not itself enforce a release time; the vault must enforce that restriction separately. We need not specify the vault’s internal engineering or recovery procedures in this paper.

If trustworthy local time cannot be established, a digitally signed, examination-specific release authorisation issued by the Central Server at the authorised release time may substitute for the local time condition, without dispensing with the prescribed threshold authorisation. In the absence of either trustworthy local time or valid central authorisation, the vault shall withhold the decryption operation.

### 7.4 Examination-Paper Encryption and Timed Release

For each accepted examination paper, the Central Server generates a fresh AES key and encrypts the paper. It encrypts a copy of that AES key separately for each authorised Edge Server using the examination centre’s authenticated public encryption key. The encrypted paper, the relevant key envelope and associated metadata are digitally signed, as described in Section 6. An Edge Server can verify and store the package on receipt, but its private decryption key must not be usable to unwrap the AES key before the authorised release time. At that time, the local vault permits the stipulated threshold-authorised decryption operation.

The AES key should be available only when required for encryption or decryption; any retained recovery copy must remain protected under appropriate key-management controls [19]. This is an implementation requirement rather than a separate architectural mechanism.

### 7.5 Short-Lived TLS and IPsec Secrets

Mutually authenticated TLS 1.3 protects communication between the Central Server and each Edge Server; IKEv2/IPsec protects traffic between their gateway routers. Both protocols automatically derive temporary traffic-protection keys. These keys provide confidentiality of data, its origin authentication and message integrity. This is distinct from authentication of the endpoints, which relies on separately protected, longer-lived credentials [16–18].

For approximately 1,000 examination centres, generation, use and retirement of temporary TLS and IPsec keys should be left to standards-conformant implementations. Examination-application software need not manage or archive these short-lived keys [16–19].

### 7.6 Protection Against Insiders and External Attackers

The safeguards must address threats originating with privileged insiders as well as external attackers. Access to calibration information and JIT audit records should be restricted; sensitive actions should require appropriate authorisation and leave tamper-evident records. Against external attackers, authenticated communications, protected gateways and isolation of the examination LAN reduce opportunities for interception and unauthorised access. As noted in Section 6, TLS and IPsec cannot by themselves prevent denial-of-service attacks or compromise of an authorised endpoint.

### 7.7 Meaning of Near-Zero-Secrecy

Near-zero-secrecy does not mean that secrets do not exist. It means minimising the information whose disclosure could compromise an examination and protecting the remainder for only as long as necessary. Public questions and open algorithms eliminate the need to conceal most examination content and design. Operational psychometric values, JIT seeds and cryptographic keys remain protected through vault-based controls, selective threshold authorisation and established industry practice.

## 8. Multilingual Question Banks and Translation Quality Assurance

### 8.1 Objectives and Challenges

The proposed public bank contains questions and their approved variants in English and twelve Indian languages so that candidates in a given examination session receive the same underlying questions irrespective of the language selected. The primary challenge is to preserve the scientific and mathematical meaning of each question, including its answer options and distractors. Literal translation alone is insufficient: small changes in a condition, negation, qualifier or technical expression can change the problem being posed.

Translation is therefore integrated into question-bank development, well before the examination paper is assembled. The proposed workflow combines preparation of clear English source questions, automated translation with protected mathematical notation, and verification by bilingual subject experts.

### 8.2 Preparing Translation-Friendly English Questions

Before translation, subject experts review the wording of each approved English question variant for avoidable ambiguity, idiomatic language, complicated sentence structure and expressions likely to be misunderstood when translated into other languages. The underlying question templates need not undergo a second review solely for translation: their conceptual and structural correctness is addressed during question-bank development. However, recurring terminology or wording problems discovered across variants may warrant revision of the relevant template or generation rules.

Where useful, experts redraft an English question in simpler, more explicit language while preserving the quantities, assumptions, logical conditions, intended reasoning and correct answer. For example, “Two balls are drawn without replacement” may be expressed as “Two balls are drawn one after another. The first ball is not returned before the second is drawn.” Difficult expressions identified during translation—such as “at least,” “at most,” “unless,” “without slipping” or “neglect air resistance”—can similarly be clarified in the English source and translated consistently in later questions. Such changes must not supply a solution clue or alter the competence being tested.

Preferably, source wording and translations are settled before psychometric calibration. Changes after calibration that could affect comprehension or solution strategy require subject review and, where necessary, renewed calibration or withdrawal from operational eligibility.

### 8.3 Translation, Verification and Expert Review

For each approved question variant, a six-step, technology-assisted process is proposed. This is a proposed workflow, not an established six-step standard.

1. Parse the question and answer options to identify mathematical expressions, symbols, units, chemical formulae and other elements that must remain unchanged; protect these using placeholders or an equivalent structured representation.

2. Identify scientific and technical terms and consult approved bilingual terminology, including resources of the Commission for Scientific and Technical Terminology (CSTT), where applicable [25].

3. Generate draft translations using suitable neural machine-translation tools, such as BHASHINI [26] or IndicTrans2 [23], guided by the approved terminology and protected tokens.

4. Restore protected notation and check that all answer options, quantities, units, diagrams and references match the English source.

5. Run automated quality checks, including structured comparisons of numerical values, logical conditions, negations and answer keys; back-translation may flag possible discrepancies but cannot establish equivalence.

6. Have bilingual subject experts familiar with the relevant school curriculum review meaning, readability, distractors and rendering on the candidate interface, and approve or return the question for revision.

The following example illustrates the preservation of mathematical content and the translation of scientific terminology. The answer choices are retained in the same order; the translation of pedagogical distractor logic is not discussed here.

**English question**: A solid sphere of mass $M = 2$ kg and radius $R = 0.5$ m rolls without slipping down an inclined plane making an angle $\theta = 30°$ with the horizontal. Calculate the acceleration, a, of the centre of mass of the sphere. Take acceleration due to gravity, $g = 10 \text{ m/s}^2$.

**Hindi question**: द्रव्यमान $M = 2$ kg तथा त्रिज्या $R = 0.5$ m का एक ठोस गोला क्षैतिज से $\theta = 30°$ का कोण बनाने वाले एक आनत तल पर बिना फिसले लुढ़कता है। गोले के द्रव्यमान केंद्र के त्वरण a की गणना कीजिए। (गुरुत्वीय त्वरण $g = 10 \text{ m/s}^2$)।

The options to be selected by candidates for the question in both languages are:

(A) $(5/7)\, g \sin \theta = 3.57 \text{ m/s}^2$

(B) $(2/5)\, g \sin \theta = 2.00 \text{ m/s}^2$

(C) $(1/2)\, g \sin \theta = 2.50 \text{ m/s}^2$

(D) $g \sin \theta = 5.00 \text{ m/s}^2$

In this example, the phrase “rolls without slipping” must convey the physical constraint accurately; symbols, values and units are preserved. The Hindi version and its display still require approval by bilingual Physics experts. The example illustrates the procedure, rather than demonstrating psychometric equivalence.

When reviewers find an expression difficult to translate, they may improve the translation or propose clearer English wording, with corresponding re-review of all affected versions. Only questions whose required language versions have passed verification enter the operationally eligible pool. Approved versions share the same question identifier and revision identifier, enabling JIT assembly to select a question once and retrieve all language versions without translating on examination day.

Following JIT assembly, a small panel of subject and language experts *may* conduct a brief final sanity check for display errors, ambiguity or mismatches. This is not a second translation exercise. A substantive defect requires replacement with another previously approved, psychometrically eligible question and revalidation of the assembled paper; last-minute uncalibrated rewriting is not advisable.

### 8.4 Psychometric Assumption and Future Evaluation

The assembly procedure in Section 5 uses one calibrated set of item-response parameters $(a, b, c)$ for each question variant. For operational purposes, approved translations are assumed to share the same item-response function $P(\theta)$. JIT assembly therefore computes a single Test Characteristic Curve (TCC) and Test Information Function (TIF) for the paper, rather than separate TCC and TIF curves for each examination language.

This is a practical modelling assumption, not an empirical finding that translation leaves difficulty unchanged. Content equivalence and expert approval reduce the risk of language-induced differences but cannot demonstrate psychometric equivalence. Independent calibration of every translated version is unlikely to be feasible initially, particularly where response counts in some languages are small.

As response data become available from subsequent examination cycles, the examination authority should investigate whether candidates of comparable proficiency, answering different language versions of the same question, exhibit significantly different response patterns. Where sufficient data are available, Differential Item Functioning (DIF) analysis [20] may be employed to identify questions for which the probability of a correct response appears to depend on the language version administered, even after accounting for differences in candidate proficiency. Such findings should be investigated by subject and language experts to determine whether revisions to the English source question or its translations are necessary.

Multilingual fairness is thus addressed initially through translation-friendly source questions, controlled translation and expert verification, while empirical assessment of effects of residual language remains an important subject for future research.

## 9. Examination Administration and Evaluation

### 9.1 Candidate Authentication and Examination Readiness

The administration of an examination is the responsibility of the Edge Servers at each examination centre. Before the session begins, the server identifies each candidate using her admit card with her information embedded in a QR code and using the prescribed biometric-identity-verification procedure. It then associates that candidate with a dedicated tablet terminal. Once the final paper has been securely received and released for use, the Edge server can administer the examination.

### 9.2 Question Presentation and Response Recording

During the examination, the Edge Server displays one question at a time on the candidate’s tablet, together with its answer choices, viz. MCQ options, and controls to select an option, submit her response, skip a question, and return to an earlier question. A candidate may revise an answer until end of the session. The Edge Server maintains the latest confirmed response for each question.

All candidates in a session receive the same underlying questions, although the Edge Server may shuffle question order for individual candidates. The candidate’s selected response is transmitted to the Edge Server, durably recorded and then acknowledged. The server—not the tablet—maintains the persistent response state for each candidate. A tablet needs only enough processing and memory to display the current question, accept input and communicate with its local server.

Each Edge Server ordinarily serves approximately 200 candidate tablets. Since question delivery and response recording take place locally at the examination centre, these interactions impose no corresponding real-time workload on the Central Server. The performance and reliability of the Edge Server and its local wireless network must nevertheless be validated under realistic examination conditions.

**Connection Failure:** If the wireless connection fails, the candidate’s last acknowledged responses should remain available at the Edge Server. Following re-connection, the candidate should be able to resume from the server-held examination state.

**Tablet Failure and Replacement.** If a candidate's tablet fails during the examination, it can be replaced without loss of previously recorded responses, since the Edge Server maintains the authoritative examination state. A secure session-handover protocol would reauthenticate the candidate using the admit card and biometric verification; associate the replacement tablet with the existing examination session; invalidate the previous tablet session so that subsequent interactions from the failed tablet are rejected; and restore the candidate's examination state. The Edge Server would log the interruption, replacement and resumption, including any authorised adjustment to the examination time. The detailed design of the handover protocol, including rules governing exceptional interruptions and compensation for lost time, is beyond the scope of this paper and would require validation before operational deployment.

### 9.3 Grading and Student Response Records

At the end of the examination, the Edge Server evaluates the candidate’s answers against the authoritative answer key and prescribed marking scheme. The server generates a Student Response Record (SRR) for each candidate, containing the submitted responses, the marks awarded, and relevant identifiers such as the examination session, centre and candidate, together with a timestamp.

The Edge Server digitally signs each SRR. The signed SRR constitutes an authenticated record of the answers and marks recorded by the examination system. It may subsequently be made available to the candidate as a digital receipt. A digital signature makes subsequent alteration detectable against the signed record; it does not, by itself, establish that the original input was captured without error.

### 9.4 Consolidation and Candidate Access to Student Response Records

After generating and individually signing the SRRs, the Edge Server reconciles these records against the list of candidates who appeared for the examination, accounting for any exceptional or incomplete examination sessions. It then collates all signed SRRs into a single examination centre-level file, digitally signs the file and transmits it to the Central Server. The Edge Server retains the signed file until its receipt and successful verification have been acknowledged by the Central Server.

Note, the file-level signature authenticates the examination centre’s collection of SRR, while individual signatures preserve the verifiability of each SRR within that collection.

This transfer initiated by an Edge server is a burst communication. This is consistent with the proposal that communication between an edge server and the central server is on required basis.

The Central Server receives the signed files from all examination centres, verifies the examination centre-level signatures and the individual SRR signatures, and checks the completeness and consistency of the received submissions. Once the required centre files have been received and reconciled, it collates them into an examination-wide, session-specific collection, digitally signs that collection and stores it securely. The Central Server thereby authenticates the consolidated examination-wide, session-specific record without replacing the signatures generated at examination centres.

The authenticated SRRs may then be forwarded to the student/public-facing Web Server, with responsibility to provide each candidate access to her own record in accordance with the authority’s publication schedule and access controls. Keeping this public-facing service distinct from the examination and consolidation servers limits the exposure of those operational systems.

The resulting sequence is: SRR capture at Edge Server; local grading; individual signing of SRR; examination centre-level collation of SRRs and signing; transfer to and verification by the Central Server; examination-wide, session-specific collation, signing and storage; and controlled access through the student-facing Web Server. The operations, from signing of SRRs by Edge servers to collation and signing by Central server, require secure access to public-key certificates and private-keys. The signing keys and associated certificates are managed using the secure key-management infrastructure described in Section 7.

# 10. Validation, Implementation and Governance

## 10.1 Scope and Validation Objectives

The architecture developed in the preceding sections is a proposed design, not a system whose performance at national scale has yet been established. Before adopting it for a high-stakes examination, the processes for developing the Question Bank, computing psychometric parameters, implementing security controls and administering examinations at centres must be tested together. Validation should assess not only whether individual components work, but whether the complete system satisfies predefined requirements under realistic conditions.

The principal validation questions are (i) whether a sufficiently large pool of approved and reliably calibrated questions can be sustained; (ii) whether just-in-time (JIT) assembly can consistently produce papers meeting specified psychometric targets; (iii) whether secure distribution and centre-level administration remain reliable under adverse conditions; and (iv) whether the resulting candidate records can be independently verified. Acceptance criteria, tolerances and failure-handling rules should be fixed before operational trials.

## 10.2 Question-Bank and Psychometric Validation

Validation of the Question Bank involves two complementary activities: identifying and correcting defects in questions, and estimating the psychometric parameters needed for assembling comparable examination papers. Regular practice papers help identify ambiguous wording, incorrect answer keys and ineffective distractors. Such findings are referred to subject experts for review and correction. However, because participation and testing conditions are uncontrolled, practice-paper responses cannot be relied upon for formal IRT calibration.

Controlled pilot examinations, conducted under examination-like conditions, provide the principal empirical basis for estimating the IRT parameters $(a, b, c)$ of individual questions. Only questions that have passed the required review of content and psychometric parameters become eligible for operational assembly.

Data from an initial set of six to eight controlled pilots can be used to estimate the IRT parameters and assess their statistical uncertainty, including whether enough responses have been collected across the relevant ability range. Stronger evidence of model fit and parameter stability requires independent response data: for example, a second set of pilots during the first year, or examination responses collected across multiple sessions in the first operational year. Model fit can then be examined by comparing observed response patterns with probabilities predicted by the previously fitted IRT model. Parameter stability can be assessed by comparing estimates obtained from separate datasets after placing them on a common ability scale and allowing for sampling uncertainty. Until such independent evidence is available, initial calibration should be viewed as provisional rather than fully validated.

Since questions are publicly accessible, these later studies must also investigate whether prior exposure or familiarity affects parameter estimates in any significant way. Public availability does not necessarily imply actual prior familiarity. Similarly, the working assumption in Section 8 that approved translations share the same IRT parameters should be investigated when sufficient language-labelled response data become available. Questions whose estimates are too imprecise for operational use should remain ineligible; questions showing poor fit or unstable parameters in later validation should be reviewed, recalibrated or withdrawn.

The JIT assembly procedure should be tested through repeated simulations using a realistically sized pool of eligible questions. Each simulation should measure assembly time and determine whether the selected paper’s Test Characteristic Curve (TCC) and Test Information Function (TIF) satisfy prescribed eligibility conditions and comparability tolerances. Simulations should also examine whether comparable papers can be assembled for several examination sessions when fewer eligible questions are available or when selection constraints are changed. The results would help establish the minimum size and composition of the calibrated Question Bank needed for reliable operation. Psychometric comparability does not necessarily imply identical candidate performance; the need for subsequent normalisation of marks across examination sessions should therefore be investigated.

### 10.3 Security, Reliability and Operational Testing

An independent security review should examine the entire sequence from JIT selection and signing, encrypted distribution through timed release of decryption key, administration of examination, response recording and final record consolidation. The cryptographic mechanisms described in Sections 6 and 7 require implementation-level testing, key-management review, access-control assessment and adversarial exercises; the use of established algorithms alone does not establish end-to-end security.

Operational trials should test or measure (i) capacity of each Edge Server to serve up to 300 tablets, (ii) performance of the local wireless network, (iii) server acknowledgement to student responses and persistence, and (iv) integrity of recovery after interrupted connections or tablet replacement. Simulated failures may include power loss, server or network interruption, delayed delivery and incomplete transmission of signed SRR files. The procedures for secure session handover, incident logging, examination-time adjustments and exceptional sessions must be specified and tested before deployment.

The complete sequence involving (i) signing and verification of individual Student Response Records (SRRs), (ii) collation, signing and verification of the SRRs of all candidates at a centre, and (iii) collation, signing and verification of the signed centre files at the Central Server—should be tested for completeness, reconciliation, tamper detection and recovery. Candidate access through a separate public-facing Web Server should be tested without exposing examination-administration systems.

Recovery procedures, including those governing delayed commencement, interrupted examinations and rescheduled sessions, must preserve examination security and fairness. Where these requirements cannot be assured, the affected examination shall be suspended or rescheduled in accordance with previously established contingency procedures.

### 10.4 Phased Implementation and Pilots

A phased transition to the proposed architecture over an indicative period of one to two years would encompass Question Bank development, expert review, multilingual translation, practice examinations, controlled pilots and validation of the examination infrastructure. The actual timetable would depend on demonstrated readiness at each stage.

Pilot examinations should reproduce the intended operational procedures as closely as feasible, including candidate registration, admit cards, authentication, tablet-based delivery, JIT paper assembly (without any tests for eligibility or comparability), invigilation, scoring and signed-record consolidation. A progression from laboratory tests to selected-centre trials and then multi-centre or nationwide mock sessions would allow weaknesses to be corrected before a high-stakes launch.

Practice papers would continue to reveal defects in the Question Bank, while the initial six to eight controlled pilots would provide data for initial IRT calibration and estimation of uncertainty. A further set of controlled pilots, if feasible within the first year, could provide independent evidence about model fit and parameter stability. Otherwise these questions would require follow-up analysis of operational examination data after the first year.

### 10.5 Governance, Independent Audit and Accountability

The proposed reliance on automated generation, large-scale analytics and JIT assembly does not eliminate the need for human responsibility. Subject specialists remain accountable for content validity; bilingual experts for translation review; psychometricians for calibration and paper-comparability criteria; and security and systems specialists for implementation assurance. The examination authority retains responsibility for operational decisions, incident response and the publication of results.

An independent audit function should review the generation and approval workflow, the origin and revision history of eligible questions, calibration methodology, assembly algorithms, security controls and operational test results. Audit records should support later investigation without disclosing protected signing keys or other operational secrets. Governance should also specify how disputed questions, candidate complaints, exceptional sessions and identified defects are adjudicated and documented.

The central claim of this paper is architectural: a public, quality-assured Question Bank combined with controlled psychometric calibration, JIT assembly and cryptographically authenticated administration offers a different basis for examination security and fairness. Whether the proposed architecture achieves its intended benefits in practice must be established through the validation and staged implementation outlined above.

## 11. Conclusions

The architecture proposed in this paper represents a fundamental departure from the secrecy-based approach traditionally used for high-stakes national entrance examinations. In the traditional system, advance disclosure of examination questions constitutes a serious security failure because its confidentiality is central to its design. In contrast, the proposed near-zero-secrecy architecture envisages a large, publicly accessible, quality-assured Question Bank from which examination papers are assembled just before their administration. Advance knowledge of individual questions in the bank is therefore not, by itself, a breach of examination security. Consequently, the emphasis shifts from prolonged protection of the secrecy of examination material to ensuring the integrity of question selection, paper assembly, secure distribution, examination administration and candidate-response records, while maintaining the confidentiality of the assembled paper until its authorised release.

The proposed architecture combines technology-assisted generation of questions, expert review, psychometric calibration based on Item Response Theory (IRT), and just-in-time (JIT) assembly of examination papers. The assembly procedure seeks to ensure that papers administered in different sessions satisfy prescribed requirements for subject coverage, difficulty and measurement precision, using their Test Characteristic Curves (TCCs) and Test Information Functions (TIFs). A common set of approved questions and translations supports multilingual administration, while the psychometric equivalence of language versions remains a working assumption requiring subsequent empirical validation.

The public Question Bank, supported by technology-assisted question generation and systematic quality assurance, also reduces dependence on large, confidential question-setting committees. This does not eliminate the need for subject experts, psychometricians or independent oversight; rather, it shifts their responsibilities towards reviewing questions, validating psychometric properties and continuously improving the Question Bank.

The examination infrastructure separates centralised paper assembly and coordination from examination-centre administration. Edge Servers interact with candidate tablets, record and evaluate responses, and generate digitally signed Student Response Records (SRRs). These records are consolidated and authenticated at the examination-centre and subsequently at national level, while a separate public-facing Web Server provides candidates with authorised access to their response records. This separation of responsibilities is intended to support operational reliability, scalability and accountability.

A distinctive feature of the proposed approach is that the Question Bank is subject to continuing scrutiny and improvement. Regular practice papers can help identify ambiguous or defective questions, while controlled pilot examinations provide the empirical basis for estimating IRT parameters. Subsequent independent validation is required to establish parameter stability, assess the effects of prior familiarity with public questions and determine whether the intended comparability of examination papers can be achieved consistently.

The proposal is an architectural framework rather than a completed or experimentally validated examination system. Its adoption would require rigorous psychometric studies, repeated JIT assembly simulations, security assessments, operational trials and independently reviewed evidence of readiness. In particular, the feasibility of sustaining a sufficiently large pool of reliably calibrated public questions is central to the proposed approach.

If these requirements can be met, the architecture offers substantially reducing dependence on the secrecy of examination papers, limiting opportunities for question-paper leakage, improving transparency and enabling more systematic assessment of fairness across examination sessions. More broadly, it suggests that the security and credibility of high-stakes public examinations can be founded on openly scrutinised questions, controlled statistical calibration, cryptographic safeguards and verifiable examination procedures rather than on secrecy alone.

## Supplementary Material

A companion document, *Computational Illustrations and Algorithm Verification*, provides detailed mathematical and computational illustrations supporting the proposed architecture, including verification of the paper-assembly algorithms, simulation results, and examples of technology-assisted question generation and verification. The Supplement follows the References in this document.

***Note: While the author has developed and articulated the original ideas, technical architecture, principal arguments and intended conclusions, ChatGPT and, to a lesser extent Google Gemini, assisted in examining alternatives, identifying weaknesses, preparing or editing portions of initial drafts, developing illustrative examples, and performing simulations. The author has critically reviewed and evaluated all AI-assisted material, including mathematical exposition and simulation results. He takes full responsibility for technical content of this paper, its accuracy, interpretation of its results and its conclusions.***

## References

[1] Lord, F. M. (1980). Applications of Item Response Theory to Practical Testing Problems. Lawrence Erlbaum Associates.

[2] B. N. Jain, “A Case for Using a Publicly-available Large Question Bank to Generate Question Papers for NEET(UG) or JEE(Mains),” LinkedIn, 2 June 2025. [Online]. *Available*: https://www.linkedin.com/pulse/case-using-publicly-available-large-question-bank-generate-jain-nuxof/

[3] B. N. Jain, “Why NEET, JEE must shift to digital, online exams,” Financial Express, 5 June 2026. [Online]. *Available*: https://www.financialexpress.com/opinion/why-neet-jee-must-shift-to-digital-online-exams/4259495/

[4] Jain, B. N. (2026). Reimagining National Entrance Examinations: A Technology-Based Architecture for Secure, Fair and Resilient National Entrance Examinations, *unpublished* proposal submitted to the Empowered Committee on Examination Reforms, 2026.

[5] Stocking, M. L., Swanson, L., and Pearlman, M. (1991). Automated Item Selection Using Item Response Theory. ETS Research Report RR-91-09. DOI 10.1002/j.2333-8504.1991.tb01375.x

[6] van der Linden, W. J. (2005). Linear Models for Optimal Test Design. Springer. DOI: 10.1007/0-387-29054-0.

[7] Gierl, M. J., Lai, H., & Turner, S. R. (2012). Using automatic item generation to create multiple-choice test items. Medical Education, 46(8), 757–765. DOI: 10.1111/j.1365-2923.2012.04289.x

[8] Law, A. K. K., So, J., Lui, C. T., Choi, Y. F., Cheung, K. H., Hung, K. K.-C., & Graham, C. A. (2025). AI versus human-generated multiple-choice questions for medical education: A cohort study in a high-stakes examination. BMC Medical Education, 25, Article 208. DOI: 10.1186/s12909-025-06796-6

[9] Bock, R. D., and Aitkin, M. (1981). Marginal maximum likelihood estimation of item parameters: Application of an EM algorithm. Psychometrika, 46, 443–459. DOI is 10.1007/BF02293801.

[10] Stocking, M. L., and Lord, F. M. (1983). Developing a common metric in item response theory. Applied Psychological Measurement, 7(2), 201–210. DOI is 10.1177/014662168300700208.

[11] van der Linden, W. J. (1998). Optimal assembly of psychological and educational tests. Applied Psychological Measurement, 22(3), 195–211. https://doi.org/10.1177/01466216980223001.

[12] NIST (2015). Recommendation for Random Number Generation Using Deterministic Random Bit Generators. SP 800-90A Rev. 1. DOI 10.6028/NIST.SP.800-90Ar1

[13] NIST SP 800-38D (2007). Recommendation for Block Cipher Modes of Operation: Galois/Counter Mode (GCM) and GMAC. doi:10.6028/NIST.SP.800-38D.

[14] Moriarty, K., et al. (2016). PKCS #1: RSA Cryptography Specifications Version 2.2. IETF RFC 8017.

[15] Shamir, A. (1979). How to Share a Secret. Communications of the ACM, 22(11), 612–613. doi:10.1145/359168.359176.

[16] Rescorla, E. (2018). The Transport Layer Security (TLS) Protocol Version 1.3. IETF RFC 8446.

[17] Kaufman, C., et al. (2014). Internet Key Exchange Protocol Version 2 (IKEv2). IETF RFC 7296.

[18] Kent, S. (2005). IP Encapsulating Security Payload (ESP). IETF RFC 4303.

[19] NIST (2020). Recommendation for Key Management: Part 1 – General. SP 800-57 Part 1 Rev. 5.

[20] Holland, P. W., and Wainer, H. (eds.) (1993). Differential Item Functioning. Lawrence Erlbaum Associates.

[21] National Testing Agency (NTA), Government of India (2026). *Joint Entrance Examination (JEE Main) 2027*. Official examination documents: (a) *Information Bulletin for JEE (Main) 2027*; (b) *Syllabus for JEE (Main) 2027,* https://cdnbbsr.s3waas.gov.in/s3f8e59f4b2fe7c5705bf878bbd494ccdf/uploads/2026/10/202610241890224107.pdf.

[22] NEET(UG) 2026 Information Bulletin, https://cdnbbsr.s3waas.gov.in/s37bc1ec1d9c3426357e69acd5bf320061/uploads/2026/02/202602231394640855.pdf

[23] Gala, J., Chitale, P. A., et al (2023) IndicTrans2: Towards High-Quality and Accessible Machine Translation Models for all 22 Scheduled Indian Languages, published in Tran. on Machine Learning Research via the arXiv PDF, *Available* https://arxiv.org/pdf/2305.16307

[24] National Council of Educational Research and Training (NCERT), (2026) Textbooks PDF (I-XII). *Available* https://ncert.nic.in/textbook.php.

[25] Commission for Scientific and Technical Terminology (CSTT), Ministry of Education, Government of India, Programmes and Schemes. https://www.cstt.education.gov.in/programmes-and-schemes. *Accessed* 2 December 2026.

[26] BHASHINI, Digital India Bhashini Division, Ministry of Electronics and Information Technology, Government of India, Our Services — Neural Machine Translation. https://bhashini.gov.in/services. *Accessed* 2 December 2026.

# Computational Illustrations and Algorithm Verification

Supplementary material to:
**Reimagining National Entrance Examinations: A Technology-Based Architecture for Secure, Fair and Resilient Examinations**

Bijendra Nath Jain
Department of Computer Science and Engineering
Indraprastha Institute of Information Technology Delhi, India
bnjain@iiitd.ac.in

## Companion Paper

This document supplements the above paper, *Reimagining National Entrance Examinations: A Technology-Based Architecture for Secure, Fair and Resilient Examinations*. The main paper precedes this Supplement in the consolidated document.

## S1. Illustrative estimation of IRT parameters

This example illustrates IRT parameter calibration from simulated binary responses to ten questions by 50 candidates. (Note: the sample is insufficient for reliable unrestricted 3PL estimation for operational use in a high-stakes examination.)

### S1.1 Generation of student response data

Four groups of 13, 12, 13 and 12 students, respectively, were assigned probabilities of correct responses for five pairs of questions. Excel RAND() was used to generate students’ binary responses. These probabilities describe the simulation design, not an assumed IRT model.

The probabilities given in Table below were used to simulate how a student will respond correctly to a question.

| Group size | Q1, Q2 | Q3, Q4 | Q5, Q6 | Q7, Q8 | Q9, Q10 |
| --- | --- | --- | --- | --- | --- |
| 13 | 0.4 | 0.35 | 0.3 | 0.25 | 0.2 |
| 12 | 0.6 | 0.55 | 0.5 | 0.45 | 0.4 |
| 13 | 0.8 | 0.75 | 0.7 | 0.65 | 0.6 |
| 12 | 0.99 | 0.95 | 0.9 | 0.85 | 0.8 |

The table below gives the simulated response matrix (1 = correct; 0 = incorrect).

| Student | Q1 | Q2 | Q3 | Q4 | Q5 | Q6 | Q7 | Q8 | Q9 | Q10 |
| --- | --- | --- | --- | --- | --- | --- | --- | --- | --- | --- |
| 1 | 0 | 0 | 0 | 1 | 0 | 0 | 0 | 0 | 0 | 0 |
| 2 | 0 | 1 | 1 | 1 | 0 | 1 | 0 | 0 | 0 | 1 |
| 3 | 1 | 1 | 0 | 0 | 0 | 0 | 0 | 0 | 0 | 1 |
| 4 | 1 | 0 | 1 | 1 | 0 | 1 | 0 | 0 | 0 | 0 |
| 5 | 0 | 0 | 0 | 1 | 0 | 0 | 0 | 0 | 1 | 0 |
| 6 | 1 | 0 | 0 | 1 | 0 | 0 | 1 | 0 | 0 | 0 |
| 7 | 0 | 0 | 1 | 1 | 0 | 1 | 0 | 0 | 0 | 0 |
| 8 | 0 | 0 | 0 | 0 | 1 | 0 | 1 | 0 | 0 | 0 |
| 9 | 1 | 0 | 0 | 1 | 0 | 0 | 0 | 1 | 0 | 1 |
| 10 | 0 | 1 | 1 | 1 | 0 | 0 | 0 | 0 | 0 | 0 |
| 11 | 0 | 0 | 0 | 1 | 1 | 0 | 0 | 0 | 0 | 0 |
| 12 | 0 | 1 | 0 | 1 | 1 | 0 | 0 | 0 | 0 | 0 |

| Student | Q1 | Q2 | Q3 | Q4 | Q5 | Q6 | Q7 | Q8 | Q9 | Q10 |
|---|---|---|---|---|---|---|---|---|---|---|
| 13 | 1 | 1 | 0 | 1 | 1 | 0 | 0 | 0 | 0 | 0 |
| 14 | 1 | 1 | 1 | 1 | 1 | 0 | 0 | 1 | 1 | 0 |
| 15 | 1 | 0 | 0 | 1 | 1 | 0 | 0 | 0 | 1 | 0 |
| 16 | 0 | 0 | 0 | 1 | 1 | 1 | 0 | 1 | 0 | 1 |
| 17 | 1 | 1 | 1 | 1 | 0 | 1 | 0 | 0 | 0 | 0 |
| 18 | 1 | 0 | 1 | 0 | 0 | 1 | 0 | 1 | 0 | 1 |
| 19 | 1 | 0 | 1 | 1 | 1 | 1 | 1 | 1 | 1 | 0 |
| 20 | 1 | 0 | 0 | 1 | 0 | 0 | 1 | 0 | 0 | 1 |
| 21 | 1 | 1 | 0 | 1 | 1 | 0 | 0 | 1 | 1 | 1 |
| 22 | 0 | 0 | 0 | 0 | 0 | 1 | 0 | 0 | 0 | 0 |
| 23 | 1 | 1 | 1 | 0 | 0 | 1 | 0 | 0 | 1 | 1 |
| 24 | 1 | 1 | 0 | 1 | 1 | 0 | 0 | 0 | 0 | 1 |
| 25 | 0 | 1 | 1 | 1 | 0 | 0 | 0 | 0 | 1 | 0 |
| 26 | 1 | 0 | 1 | 0 | 1 | 1 | 0 | 0 | 0 | 0 |
| 27 | 1 | 1 | 1 | 1 | 0 | 0 | 1 | 0 | 0 | 1 |
| 28 | 1 | 1 | 0 | 1 | 1 | 1 | 0 | 0 | 0 | 0 |
| 29 | 1 | 1 | 1 | 0 | 1 | 1 | 0 | 0 | 0 | 0 |
| 30 | 0 | 1 | 1 | 1 | 1 | 1 | 1 | 1 | 1 | 0 |
| 31 | 1 | 1 | 1 | 1 | 0 | 0 | 1 | 0 | 0 | 1 |
| 32 | 0 | 1 | 0 | 1 | 0 | 0 | 1 | 1 | 0 | 1 |
| 33 | 1 | 0 | 1 | 0 | 1 | 1 | 0 | 1 | 0 | 0 |
| 34 | 1 | 0 | 0 | 0 | 1 | 1 | 0 | 1 | 1 | 1 |
| 35 | 0 | 1 | 1 | 0 | 0 | 0 | 1 | 1 | 1 | 0 |
| 36 | 1 | 1 | 0 | 1 | 0 | 0 | 1 | 0 | 1 | 1 |
| 37 | 1 | 0 | 0 | 1 | 1 | 1 | 1 | 0 | 1 | 1 |
| 38 | 0 | 1 | 0 | 1 | 1 | 0 | 1 | 1 | 0 | 0 |
| 39 | 1 | 1 | 1 | 0 | 1 | 0 | 1 | 1 | 1 | 0 |
| 40 | 1 | 1 | 1 | 1 | 1 | 1 | 1 | 1 | 0 | 1 |
| 41 | 1 | 1 | 1 | 1 | 1 | 1 | 1 | 1 | 1 | 1 |
| 42 | 1 | 1 | 1 | 1 | 1 | 0 | 1 | 1 | 0 | 1 |
| 43 | 1 | 1 | 1 | 1 | 1 | 1 | 1 | 1 | 1 | 0 |
| 44 | 1 | 1 | 1 | 1 | 1 | 1 | 1 | 1 | 0 | 1 |
| 45 | 1 | 1 | 1 | 1 | 1 | 1 | 0 | 1 | 1 | 1 |
| 46 | 1 | 1 | 1 | 1 | 1 | 1 | 1 | 1 | 1 | 1 |
| 47 | 1 | 1 | 1 | 1 | 1 | 1 | 1 | 0 | 1 | 1 |
| 48 | 1 | 1 | 1 | 1 | 1 | 0 | 1 | 1 | 1 | 1 |
| 49 | 1 | 1 | 1 | 1 | 1 | 1 | 1 | 1 | 1 | 1 |
| 50 | 1 | 1 | 1 | 1 | 1 | 1 | 1 | 1 | 1 | 1 |
| Correct % | 70 | 64 | 58 | 78 | 60 | 50 | 46 | 46 | 42 | 50 |

### S1.2 Estimation methodology

Marginal maximum likelihood calibration uses a standard-normal latent proficiency scale. For this illustration the bounds on IRT parameters are taken to be $0.05 \leq a_i \leq 5$, $-4 \leq b_i \leq 4$ and $0 \leq c_i \leq 0.30$.

For question i, the probability of a correct response is $P_i(\theta) = c_i + (1 - c_i)/[1 + \exp(-a_i(\theta - b_i))]$. Let $U_{si}$ be the binary response of a student *s* to question *i* and $\varphi(\theta)$ the standard-normal density. Assuming local independence, the marginal log-likelihood to be maximised is [1]:

$$\ell(a, b, c) = \Sigma_s \log \int [\Pi_i P_i(\theta)^{U_{si}} (1 - P_i(\theta))^{1-U_{si}}] \varphi(\theta) \, d\theta. \quad \text{(S1.1)}$$

The sum is over 50 students, the product over ten questions and the integral over the real line. Established estimation methods include the *EM* algorithm (Bock and Aitkin, 1981). Specialised software includes the open-source *R package mirt* and commercial package *IRTPRO*. For this illustration an AI-assisted Python program evaluates the integral using Gauss–Hermite quadrature and maximises the marginal log-likelihood using SciPy *L-BFGS-B*. Twenty starting configurations converged to essentially the same objective value with 61 quadrature points; the best solution was refined with 121 points. The resulting log-likelihood is −301.946901. This does not establish global optimality.

### S1.3 Estimated item parameters

The table gives the newly estimated item parameters. Note: the $c$ estimates for Q3 to Q6 reach 0.30 and the discrimination estimate $a$ for Q5 reaches 5. These boundary estimates illustrate the instability of small-sample calibration and are not suitable for operational use.

| Item | Correct % | $a_i$ | $b_i$ | $c_i$ |
| --- | ---: | ---: | ---: | ---: |
| Q1 | 70 | 1. 222 | -0. 890 | 0 |
| Q2 | 64 | 1.076 | -0.659 | 0 |
| Q3 | 58 | 3.136 | 0.346 | 0.30 |
| Q4 | 78 | 0.431 | -1.878 | 0.30 |
| Q5 | 60 | 5.00 | 0.285 | 0.30 |
| Q6 | 50 | 1.868 | 0.801 | 0.30 |
| Q7 | 46 | 2.358 | 0.508 | 0.181 |
| Q8 | 46 | 2.394 | 0.121 | 0 |
| Q9 | 42 | 1.906 | 0.520 | 0.109 |
| Q10 | 50 | 0.948 | 0.001 | 0 |

Figure S1.1 displays the $P_i(\theta)$ functions with the above IRT parameters for the 10 questions, Q1 to Q10.

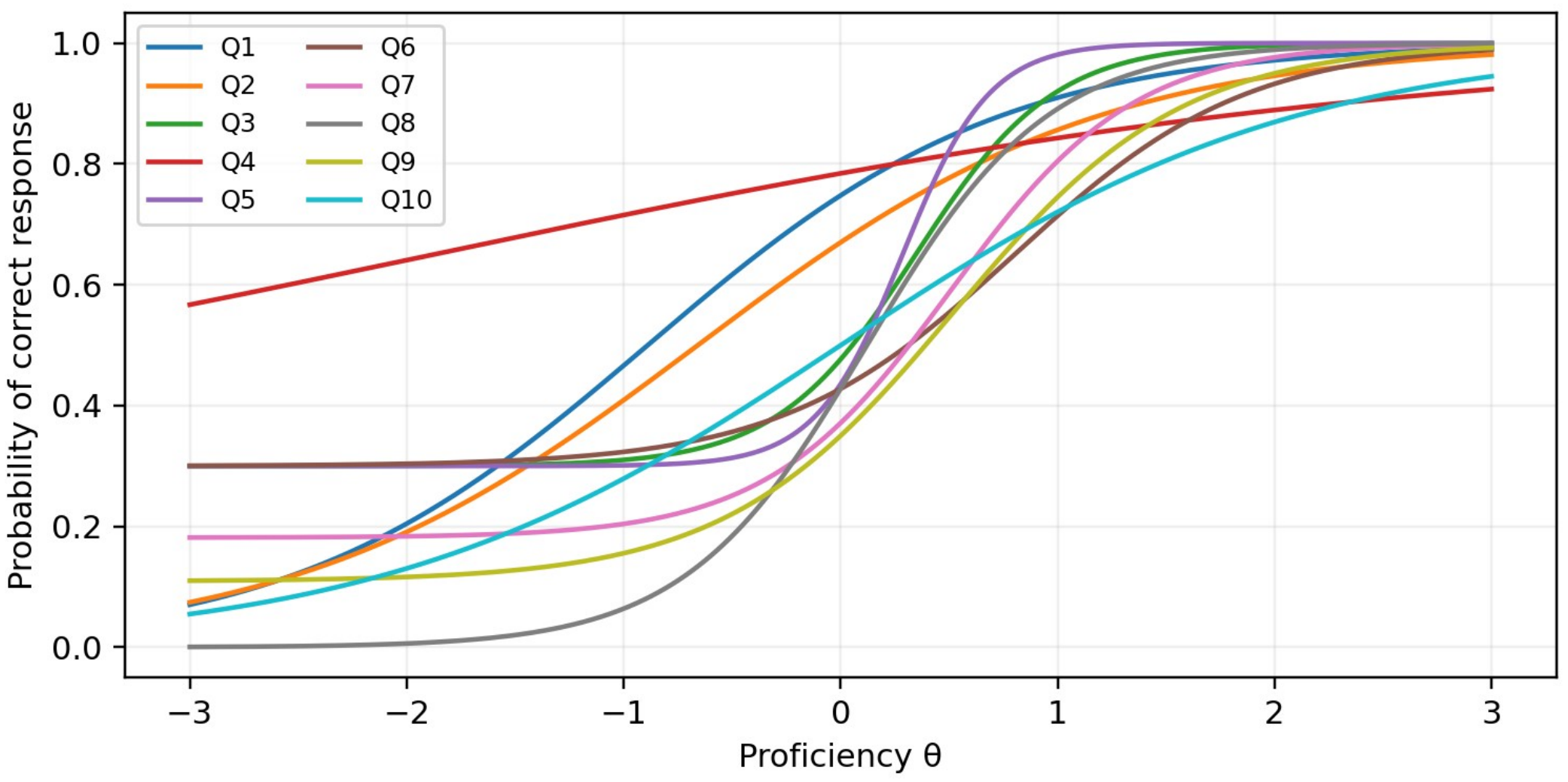

Figure S1.1: Item Response Functions for the ten questions.

The parameter $c_i$ represents the lower asymptote of the item response function as $\theta$ approaches $-\infty$. It does not necessarily equal the probability of a correct response at the lower end of the displayed proficiency range. For example, although the estimated $c_i$ for Q4 is 0.30, its relatively low discrimination parameter (0.431) and negative difficulty parameter (−1.878) result in $P_4(-3) \approx 0.567$. The curves for Q3, Q5 and Q6, whose estimated $c_i$ values are also 0.30, nearly coincide at the lower end of the displayed range.

### S1.4 From item parameters to paper characteristics

The TCC is the sum of item response probabilities; the TIF is the sum of item information under local independence. These quantities are functions of proficiency, not averages of item parameters.

$$T(\theta) = \Sigma_i P_i(\theta) \quad (S1.2)$$

$$I(\theta) = \Sigma_i [P_i'(\theta)]^2 / [P_i(\theta)(1 - P_i(\theta))] \quad (S1.3)$$

The table and curves, below, use the full-precision parameter estimates.

| Proficiency $\theta$ | 3PL TCC | 3PL TIF |
| --- | --- | --- |
| -2 | 2.377 | 0.586 |
| -1 | 3.229 | 1.285 |
| 0 | 5.193 | 5.252 |
| 1 | 8.386 | 4.056 |
| 2 | 9.520 | 0.826 |

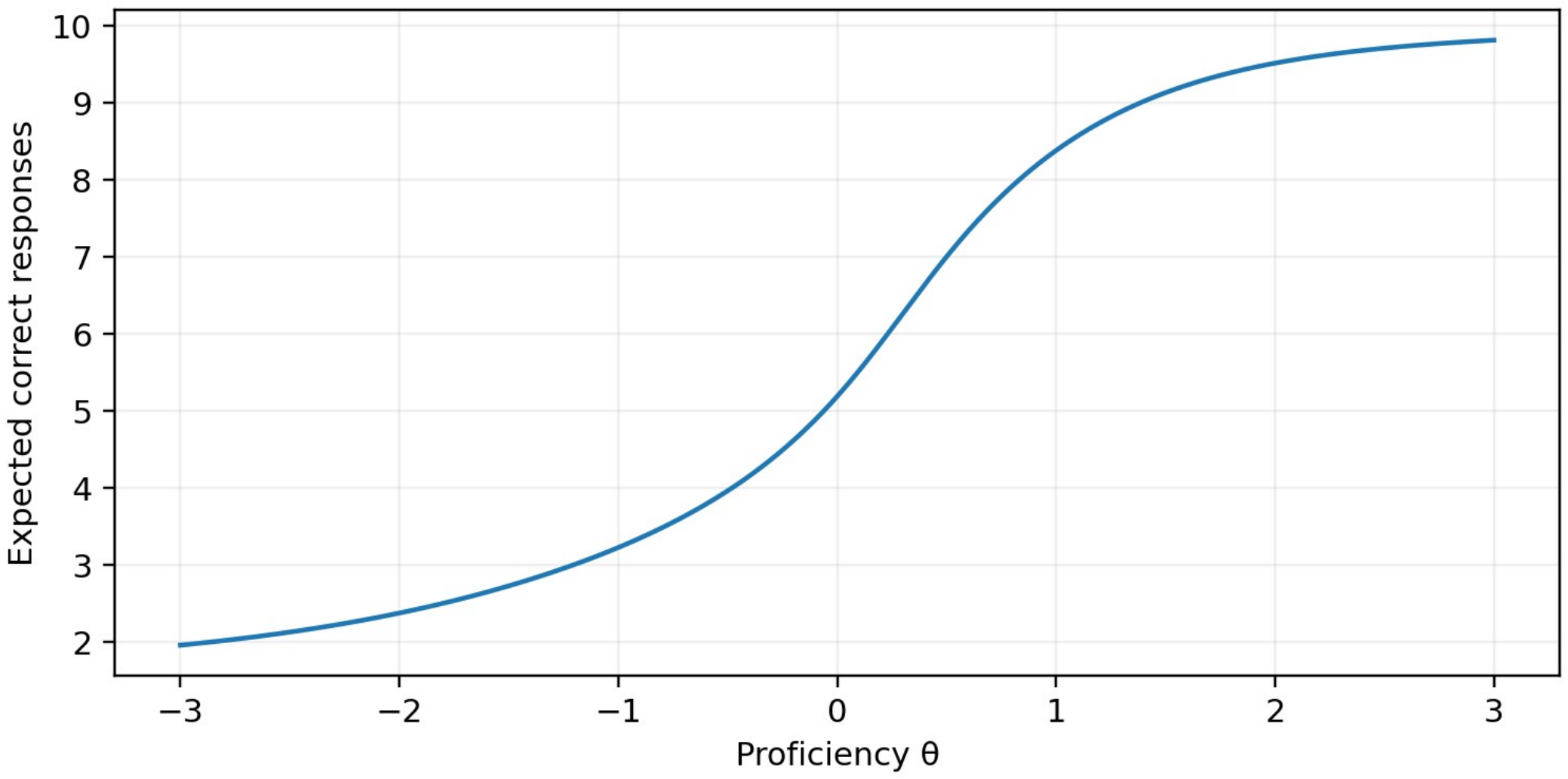

Figure S1.2: TCC($\theta$) of the question paper, or the expected number of correct responses, as a function of proficiency, $\theta$.

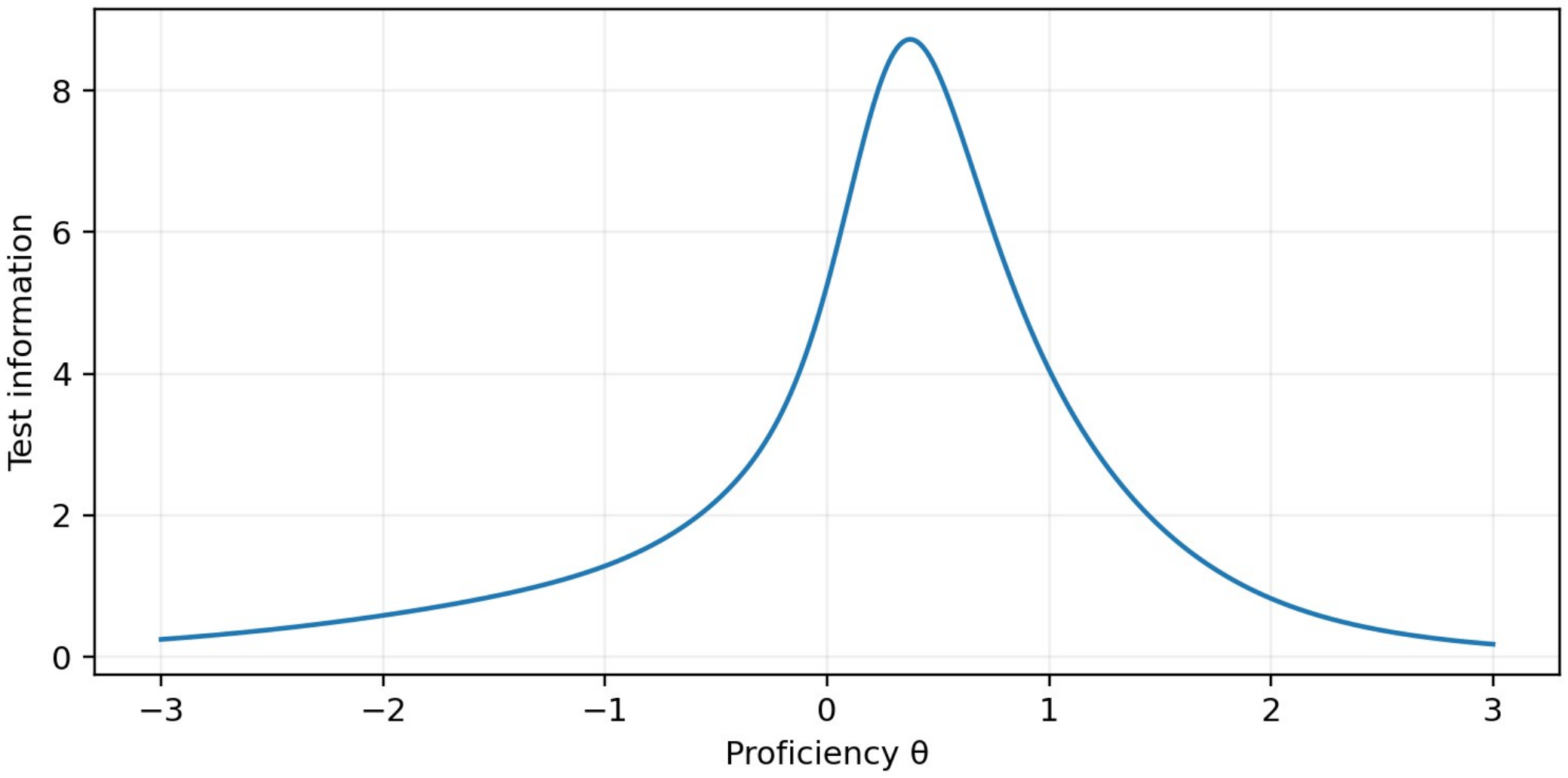

Figure S1.3: TIF($\theta$) of the question paper as a function of proficiency, $\theta$.

Operational calibration requires substantially larger response datasets, common-scale linking, uncertainty assessment, model-fit checks and independent validation.

## S2. Computational reproduction of Section 5

### S2.1 Generation of the synthetic question bank and discovery of educationally eligible papers

The existing simulation program was rerun for this supplement. A synthetic bank of 10,000 independent 3PL items, or questions, uses a uniformly distributed discrimination parameter, $a_i$, between 0.6 and 1.8, normally distributed difficulty, $b_i$, with mean 0.5 and standard deviation 1, and a uniformly distributed lower asymptote, $c_i$, between 0.12 and 0.25. NumPy default_rng uses seed 20261106. Each paper contains 100 distinct items sampled uniformly without replacement within the paper.

For each of 1,000 discovery papers generated for the purpose, compute TCC and TIF at $\theta$ = 0, 0.5, 1, 1.5, 2. At each grid point the 65th percentile of discovery TCC values defines the upper bound X and the 35th percentile of TIF values defines the lower bound Y. Freeze these bounds. A paper is educationally eligible only if its TCC does not exceed X and its TIF is at least Y at every point. Of the 1,000 papers generated, 185 are eligible.

| $\theta$ | TCC upper | TIF lower |
| --- | --- | --- |
| 0 | 51.118 | 16.31 |
| 0.5 | 60.296 | 18.354 |
| 1 | 69.313 | 18.305 |
| 1.5 | 77.446 | 16.196 |
| 2 | 84.138 | 12.987 |

### S2.2 Identification of the TARGET

For each eligible reference paper, count the other eligible papers whose TCC differs by at most one expected correct answer and whose TIF differs by at most 10% of the reference TIF at every grid point. Select a reference with the largest count. The simulation selects discovery paper 38, with 119 comparable neighbours among the other 184 eligible papers (64.67%). Figure S2.1 displays a dot-plot of all 1,000 discovery papers with TCC($\theta^{¿}$) on x-axis and TIF($\theta^{¿}$) on the y-axis. The Target paper, $R^*$, is also identified. Any assembled paper, S, which is eligible, and satisfies conditions:

$$T_{R^{¿}}(\theta_j)-\varepsilon_T \le T_S(\theta_j) \le T_{R^{¿}}(\theta_j)+\varepsilon_T, j=1,\ldots,5 \quad \text{(S2.1)}$$

$$(1-\varepsilon_I) I_{R^{¿}}(\theta_j) \le I_S(\theta_j) \le (1+\varepsilon_I) I_{R^{¿}}(\theta_j), j=1,\ldots,5 \quad \text{(S2.2)}$$

is considered to be comparable to $R^*$. In the above, comparability tolerances $\varepsilon_T=1$, and $\varepsilon_I=0.10$, or 10%.

| **θ** | **Target TCC,** $T_{R^{¿}}(\theta_j)$ | **Target TIF,** $I_{R^{¿}}(\theta_j)$ |
|---|---|---|
| 0 | 49.413 | 17.452 |
| 0.5 | 58.639 | 19.899 |
| 1 | 67.918 | 19.888 |
| 1.5 | 76.341 | 17.602 |
| 2 | 83.318 | 14.139 |

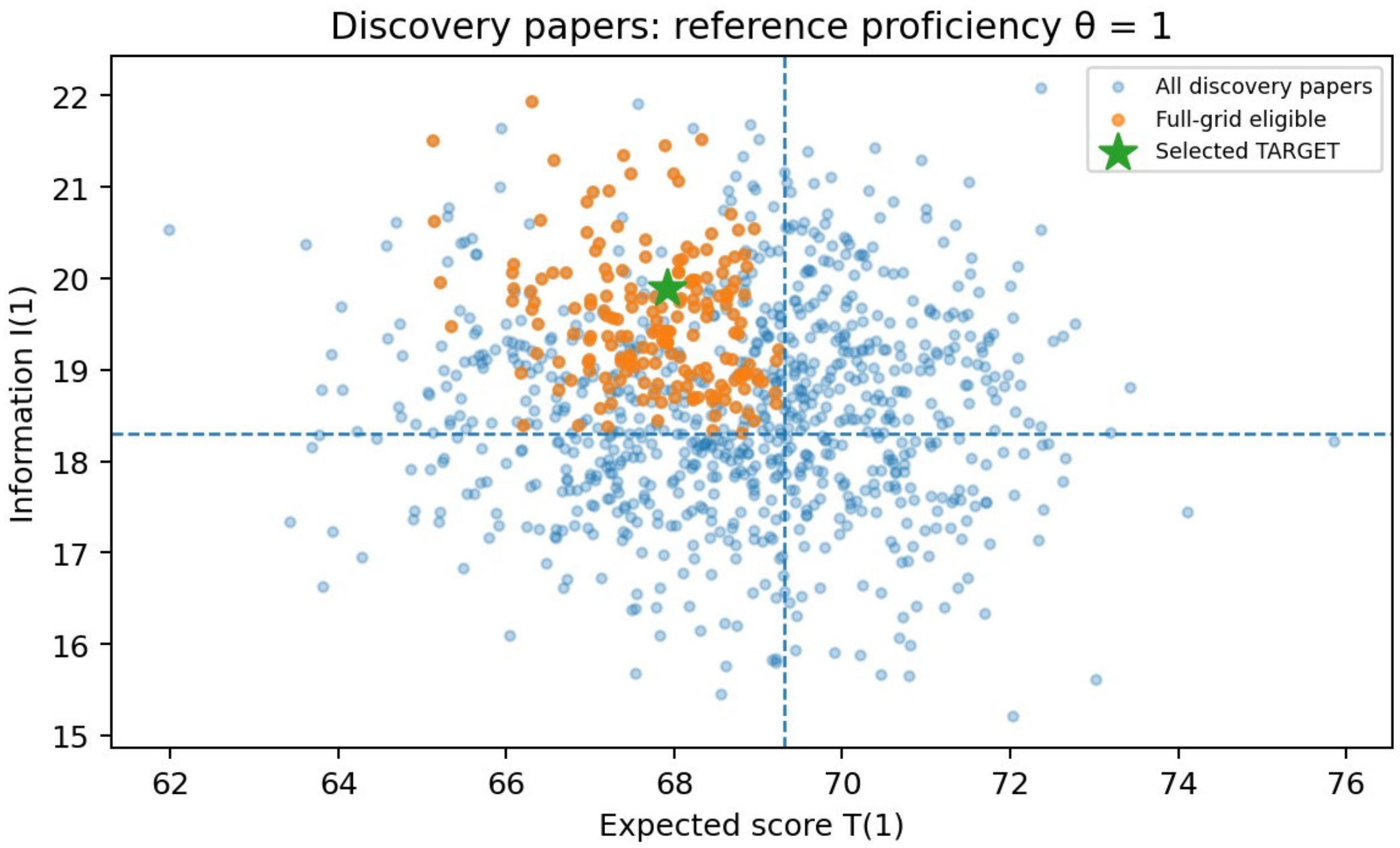

Figure S2.1: Discovery papers, educationally eligible papers and selected TARGET.

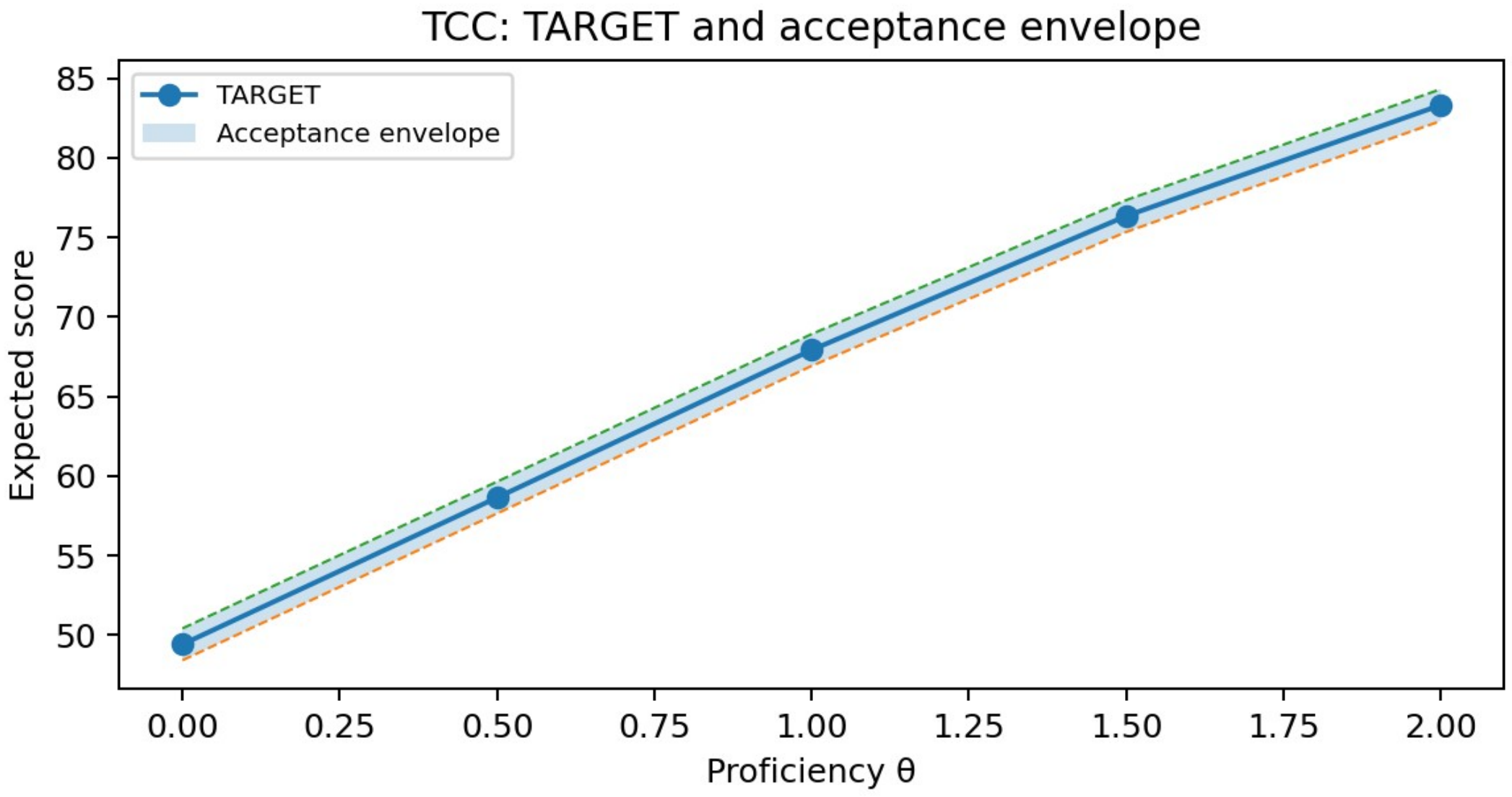

Figure S2.2: TCC comparability envelopes around the TARGET.

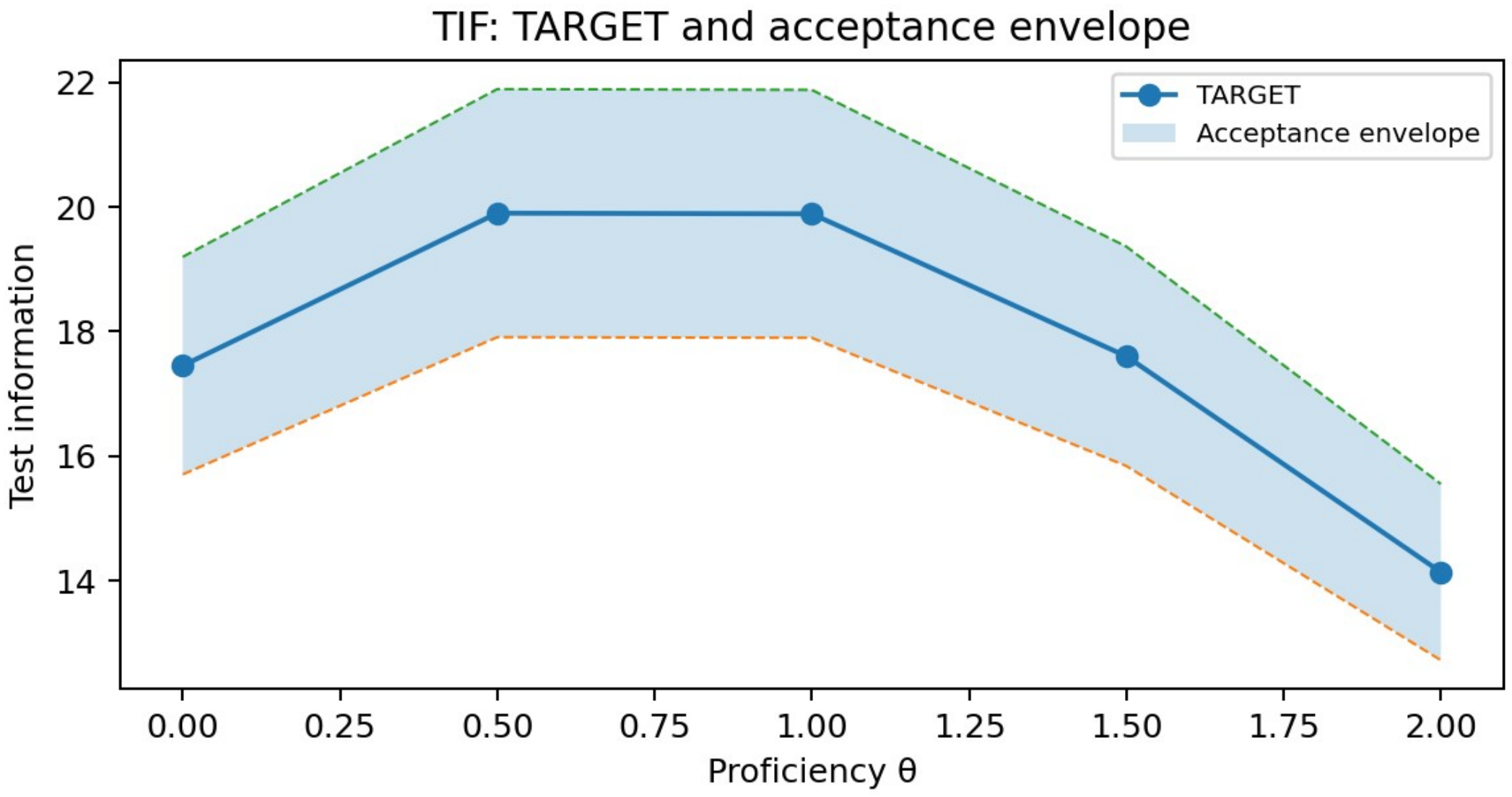

Figure S2.3: TIF comparability envelopes around the TARGET.

### S2.3 Independent validation of the selected TARGET

Generate 10,000 fresh papers from the same synthetic bank, without changing the educational bounds, TARGET or comparability tolerances. First test eligibility, then compare eligible papers against the fixed TARGET using (S2.1) and (S2.2). This independent sample assesses acceptance yield without selecting the TARGET again.

| Measure | Validation result |
| --- | --- |
| Generated papers | 10,000 |
| Eligible papers | 1,942 |
| Eligible and comparable | 1,155 |
| Eligibility fraction | 19.42% |
| Conditional comparability (1,155/1,942) | 59.47% |
| Overall usable yield (1,155/10,000) | 11.55% |

Estimated mean attempts are $1/0.1155 = 8.66$ for multiple-session assembly and $1/0.1942 = 5.15$ for single-session assembly, assuming independent draws with stable acceptance probability. The synthetic experiment omits topic/template constraints and does not establish operational acceptance rates or fairness.

## S3. Verification of the three algorithms

A Python reference implementation was developed and executed for each algorithm. Expected outcomes were determined independently from deliberately constructed inputs or structural invariants and compared with the program output. The tests were rerun for this revision.

### S3.1 Algorithm 5.1 — TARGET identification (§5.7)

The objective is to verify that the selected eligible reference has the largest number of other eligible papers comparable to it. Six fabricated papers A–F are represented directly by five TCC and five TIF values; these are decision-logic test inputs, not actual calibrated papers. At every grid point $X = 70$, $Y = 15$, $εT = 1$ and $εI = 0.10$.

| Paper | TCC (same at all five points) | TIF (same at all five points) |
| --- | --- | --- |
| A | 65 | 20 |
| B | 65.5 | 20 |
| C | 66 | 20 |
| D | 66.5 | 20 |
| E | 69 | 20 |
| F | 72 | 20 |

F is ineligible. The following manually calculated matrix records whether each other eligible paper is comparable to the reference in the row. A 1 denotes comparable, 0 denotes not comparable.

| Reference | A | B | C | D | E | Count |
|---|---|---|---|---|---|---|
| A | — | 1 | 1 | 0 | 0 | 2 |
| B | 1 | — | 1 | 1 | 0 | 3 |
| C | 1 | 1 | — | 1 | 0 | 3 |
| D | 0 | 1 | 1 | — | 0 | 2 |
| E | 0 | 0 | 0 | 0 | — | 0 |

Either B or C is a correct TARGET. The Python program returned B and exactly the expected neighbour counts. The six test cases below include variations of the original collection and two direct comparability checks.

| Case | Constructed input / change | Expected and observed |
|---|---|---|
| **Tie** | TCC A to TCC F: 65, 65.5, 66, 66.5, 69, 72 | B or C; B selected |
| **Unique** | 64.5, 65.5, 66.5, 68 | B selected |
| **None** | Original; upper bound 60 | No TARGET selected |
| **Singleton** | Original; upper bound 65 | A; zero neighbours |
| **One-point failure** | Change C fifth TCC to 67.1 | C not comparable to A |
| **Boundary** | Original A and C | Comparable |

A Python program implementing the TARGET identification algorithm was developed and tested using the fabricated discovery papers described above. For each test case, the expected outcome was determined manually and compared with the output of the program. The program correctly identified the five educationally eligible papers, computed the expected neighbour counts and selected B as TARGET. It also produced the expected outcomes for the modified cases, including no eligible paper and a single eligible paper. The comparability tests confirmed that a violation at even one grid point results in non-comparability and equality with the tolerance is permitted.

### S3.2 Algorithm 5.2 — JIT acceptance (§5.10)

The TARGET is fixed at TCC = 68 and TIF = 20 at all five grid points. Eligibility bounds are $X = 70$ and $Y = 15$ at every point; comparability tolerances are $εT = 1$ for TCC and $εI = 0.10$ (10%) for TIF. Structural validity is also required. For single-session use only structural validity and educational eligibility are required.

For example, a candidate with TCC 68.5 and TIF 19 at every point is eligible and comparable (deviations 0.5 and 5%). A candidate with TCC 71 and TIF 20 fails eligibility and must be rejected in both modes. A candidate with TCC 66 and TIF 20 is eligible but exceeds the TCC comparability tolerance, so is accepted only in single-session mode.

Eight scenarios were programmed and tested in both modes. The table lists the independently expected decisions; the executed program matched every entry.

| Case | TCC / TIF | Multiple | Single |
| --- | --- | --- | --- |
| Valid | 68.5 / 19 | Accept | Accept |
| TCC eligibility | 71 / 20 | Reject | Reject |
| TIF eligibility | 68 / 14 | Reject | Reject |
| TCC comparison | 66 / 20 | Reject | Accept |
| TIF comparison | 68 / 17 | Reject | Accept |
| Boundary | 69 / 22 | Accept | Accept |
| Wrong count | 68 / 20 | Reject | Reject |
| Curriculum violation | 68 / 20 | Reject | Reject |

A ninth test changed only the fifth TCC component from 68 to 69.1 and correctly rejected the multiple-session candidate. Wrong-count and curriculum-violation cases supply a false structural-validity flag; the program does not implement the curriculum checker itself. The tests do not establish termination within a deadline.

### S3.3 Algorithm 5.3 — Randomised template and question selection (§5.13)

The fabricated bank contains ten templates and 29 approved variants. The program must select five distinct templates, at most two from each topic, and one approved variant per selected template.

| Topic | Templates | Variants per template | Questions |
| --- | --- | --- | --- |
| 1 | T1, T2, T3, T4 | 3 | 12 |
| 2 | T5, T6, T7 | 2 | 6 |
| 3 | T8, T9 | 4 | 8 |
| 4 | T10 | 3 | 3 |
| Total | 10 | — | 29 |

For illustration, templates T2, T4, T6, T8 and T10 (numbered consecutively by topic) with variants 3, 1, 2, 4 and 2 respectively constitute a valid paper. This is an illustrative outcome, not a recorded trial. The available template capacity is $2 + 2 + 2 + 1 = 7$, so a request for eight templates is infeasible.

The Python program was developed and tested using 10,000 seeds (0–9999). For each generated paper the expected properties are exactly five distinct templates and questions, no topic count above two, and membership of each selected variant in its template. All 10,000 trials satisfied every assertion. Two further tests checked infeasibility and deterministic replay.

| Test | Observed result |
| --- | --- |
| **10,000 trials, seeds 0–9999** | All passed: count, uniqueness, cap and variant membership |
| **K = 8, cap = 2** | Infeasible configuration rejected before drawing |
| **Repeat seed 42 with unchanged bank** | Identical template and variant lists |

The Python program uses a deterministic pseudo-random number generator to facilitate reproducibility of the verification exercise. The tests are intended to verify the correctness of the template and question selection procedure, rather than the cryptographic properties of the random number generator prescribed in Section 5.13.

## S4. AI-assisted development of the question bank

This illustration demonstrates how AI can assist in developing a curriculum-aligned question bank, beginning with the identification of topics and subtopics, followed by the generation of question templates and individual MCQs. For this illustration, the relevant NCERT textbook [2] provides the source material for identifying curriculum topics, concepts and assessable skills. The examples below draw on the exercise undertaken for Chapter 14 (Probability) of the 2026–27 NCERT Class XI Mathematics textbook.

### S4.1 Identification of curriculum topics

Given the prescribed textbook, AI may be instructed to identify its topics and organise the assessable content under each topic. For Class XI Mathematics, a *partial* illustrative list of topics is Sets, Trigonometric Functions, Sequences and Series, and Probability. This list illustrates the intended output; it is not a complete inventory of the prescribed textbook.

### S4.2 Identification of subtopics within Probability (Chapter 14)

For each topic, AI identifies concepts, definitions, principles, mathematical techniques, problem-solving skills and applications that can be assessed. For Probability, the resulting taxonomy comprises the following categories:

| Code | Subtopic / skill category |
| --- | --- |
| A | Random Experiment & Sample Space |
| B | Event & Occurrence |
| C | Types of Events |
| D | Algebra of Events |
| E | Relationships Among Events |
| F | **Axiomatic Definition of Probability** |
| G | Point Probabilities & Probability of an Event |
| H | Equally Likely Outcomes & Classical Probability |
| I | Complement Theorem |
| J | Addition Theorem — Two Events |
| K | Two-Event Probability Decomposition |
| L | Consistency & Feasibility |
| M | Counting-Based Probability |
| N | Selection / Combination Probability |
| O | Ordering / Permutation Probability |
| P | Three-Event Probability & Inclusion–Exclusion |
| Q | Applied Probability & Model Translation |

The taxonomy provides a means of organising the question bank and controlling curriculum coverage. Categories may overlap where pedagogically useful.

### S4.3 Generation of question templates

AI is instructed to propose templates that assess the concepts and skills identified in the taxonomy. A template specifies the underlying mathematical or logical model, stem pattern, allowable parameters, generation constraints, permitted variations, difficulty controls, distractor architecture and expected solution approach. Each template has a permanent identifier and is stored as a structured record, for example in JSON format.

Three examples of mathematical structures suitable for templates are:

> **Template 1:** Asymmetric set difference: Given $P(A)$, $P(B)$ and $P(A \cup B)$, determine $P(A \cap B') = P(A \cup B) - P(B)$, subject to feasibility of the supplied probabilities.
>
> **Template 2:** Complement of a union: Given $P(A)$, $P(B)$ and $P(A \cap B)$, determine $P(A' \cap B') = 1 - P(A) - P(B) + P(A \cap B)$, subject to nonnegative probabilities for all four disjoint regions.
>
> **Template 3:** Validity of a probability assignment: Determine whether probabilities assigned to the outcomes of a sample space satisfy the probability axioms.

The following is a *condensed* representation of the generated template MAXI-14-T27, corresponding to Template 3:

> **Template ID:** MAXI-14-T27
>
> **Title:** Test Validity of a Probability Assignment
>
> **Category:** F — Axiomatic Definition of Probability
>
> **Assessable skill:** Determine whether a complete assignment to sample points satisfies the axioms.
>
> **Mathematical model:** Each probability lies in $[0, 1]$ and their sum is 1.
>
> **Stem pattern:** Which of the following assignments is a valid probability assignment for the stated sample space?
>
> **Variation:** Vary the number of outcomes and rational or decimal assignments; use clones, state mutations or logical duals.
>
> **Difficulty:** Easy–Moderate
>
> **Generation constraints:** The correct assignment satisfies both axioms; invalid assignments may be used as distractors.
>
> **Distractors:** Where possible, violate exactly one axiom.
>
> **Solution approach:** Check each entry and sum the assigned probabilities.

### S4.4 Generation of questions from templates

AI generates individual MCQs by applying the variation mechanisms specified in a template. These may include clones, mirror images, graphical inversions, state mutations and logical duals. Each generated question receives a unique identifier comprising the template ID and a variation ID. Its record includes the stem, four options, proposed answer, rationale and intended difficulty.

The following two examples illustrate questions based on template MAXI-14-T27. The first is the illustrative question contained in the template record; the second is a generated MCQ record.

**MCQ ID: MAXI-14-T27-V1**

Question: A random experiment has sample space $S = \{\omega_1, \omega_2, \omega_3\}$. Which of the following assignments is valid?

Option 1: (0.2, 0.3, 0.5)
Option 2: (0.2, 0.3, 0.6)
Option 3: (−0.1, 0.4, 0.7)
Option 4: (0.2, 0.8, 0.2)
Answer and rationale: Option 1. All entries lie in [0, 1] and $0.2 + 0.3 + 0.5 = 1$.

**MCQ ID: MAXI-14-T27-V2**

Question: A random experiment has sample space $S = \{\omega_1, \omega_2, \omega_3\}$. The assigned probabilities are $P(\omega_1) = 0.25$, $P(\omega_2) = 0.35$, and $P(\omega_3) = 0.40$. Which of these statements is correct?

Option 1: The assignment is valid.
Option 2: The assignment is invalid because $P(\omega_3) > 0.35$.
Option 3: The assignment is invalid because the probabilities are unequal.
Option 4: The assignment is invalid because $P(\omega_1) < 0.5$.
Answer and rationale: Option 1. All three probabilities lie in [0, 1] and $0.25 + 0.35 + 0.40 = 1$.

The number of questions generated from a template is not fixed; it depends on the number of valid and pedagogically useful variations. Generated questions remain subject to the academic quality-assurance, expert review, psychometric calibration and approval procedures described in the main paper before becoming eligible for operational use.

## Reproducibility and scope

The accompanying electronic material comprises estimate_irt_parameters.py, response_matrix.csv, reproduce_section5.py and verify_algorithms.py, together with numerical outputs and figures. The exercises illustrate calibration, simulation and reference decision logic; they do not establish production software correctness, cryptographic conformance or operational timing.

## References

[1] Bock, R. D., and Aitkin, M. (1981). Marginal maximum likelihood estimation of item parameters: Application of an EM algorithm. Psychometrika, 46, 443–459.

[2] **National Council of Educational Research and Training** (NCERT), (2026) Textbooks PDF (I-XII), available https://ncert.nic.in/textbook.php.